\documentclass[article,amsmath,amssymb,aps,superscriptaddress, nofootinbib]{revtex4-2}
\usepackage{booktabs}
\usepackage{adjustbox}
\usepackage{braket}
\usepackage{amsmath}
\usepackage{amssymb}
\usepackage{mathtools}
\usepackage{tcolorbox}
\usepackage{enumitem}
\usepackage{bbm}
\usepackage{bm}
\usepackage{geometry}
\usepackage{url}
\usepackage{amsthm}
\usepackage[normalem]{ulem}
\newtheorem{lemma}{Lemma}
\newtheorem{defn}{Definition}
\newtheorem{theorem}{Theorem}

\usepackage{comment}
\usepackage{tikz}
\usetikzlibrary{quantikz2}

\usepackage[utf8]{inputenc}
\usepackage[T1]{fontenc}
\usepackage{xcolor}
\definecolor{pennylaneblue}{RGB}{14,170,249}
\definecolor{darkgreen}{RGB}{53, 173, 31}
\usepackage[colorlinks=true, allcolors=pennylaneblue]{hyperref}
\usepackage{cleveref}

\begin{document}

\title{Quantum algorithm for computing radiative opacities of hot dense plasmas}

\author{Mason L. Rhodes}
\author{Torin F. Stetina}
\affiliation{Xanadu, Toronto, ON, M5G2C8, Canada}

\begin{abstract}
    Radiative opacity characterizes energy transport in high-energy-density matter, from the radiation drive of inertial confinement fusion and X-ray free-electron laser experiments to the solar interior near the base of the convection zone. However, discrepancies between measurements and models persist, most prominently for the iron and oxygen opacities measured at the Z facility of Sandia National Laboratories. Classical first-principles methods must average over the large number of contributing electronic configurations, which introduces errors that are difficult to control. We present an end-to-end fault-tolerant quantum algorithm to compute the frequency-resolved dipole strength, and subsequently the opacity, of hot dense plasmas in the linear-response limit. The quantum algorithm relies on the following innovations introduced in this work: a  hybrid state-preparation algorithm efficiently loading a thermal reference configuration and a stencil block encoding of the dipole perturbation. Moreover, the dipole spectrum is estimated from the transition-frequency histogram rather than a time-series measurement of the Green's function, improving shot counts at finite temperature. Combining these innovations, we use PennyLane to estimate Toffoli and logical-qubit counts for calculating the opacity of iron and oxygen at the Z facility conditions.
\end{abstract}

\maketitle

\section{Introduction}

Radiative opacity measures the frequency-resolved photon absorption and scattering that dictate how energy flows wherever radiation is the primary driver of energy transport. It fixes the radiation drive and preheat of inertial confinement fusion~\cite{Lindl:2004a, Hu:2014a, Betti:2016a, Hurricane:2023a}, determines how samples imaged by X-ray free-electron lasers absorb and emit light~\cite{Vinko:2012a, Zastrau:2021a}, and more generally underlies transport in high-energy-density matter~\cite{Graziani:2014a, Falk:2018a, Vorberger:2026a}, including the structure and evolution of solar interiors. In the radiative zone of the Sun it controls the temperature gradient, which directly impacts the depth of the convection zone, the sound-speed profile, and the inferred helium abundance~\cite{Basu:2008a, Serenelli:2009a, Villante:2014a, Buldgen:2019a, Buldgen:2024a, Buldgen:2025a}. However, revisions to the photospheric metallicity derived from three-dimensional radiation-hydrodynamic model atmospheres with improved nonlocal thermodynamic equilibrium line formation~\cite{Asplund:2009a, Asplund:2021a} lowered the model opacity in the radiative zone and pushed simulations farther away from seismological inferences~\cite{Bahcall:2005a, Villante:2010a, Vinyoles:2017a}.

Among the constituents of the solar interior, iron is one of the most important contributors at the base of the convection zone. Experiments at Sandia National Laboratories' Z facility have measured iron opacities 30--400\% higher than state-of-the-art model predictions, depending on wavelength~\cite{Bailey:2015a,Nagayama:2016a}, motivating independent measurements at the National Ignition Facility~\cite{Perry:2017a, Perry:2020a, Opachich:2022a, Opachich:2026a}. Proposed refinements, including core-excitation resonances in R-matrix calculations~\cite{Nahar:2016a, Blancard:2016a, Nahar:2016b, Pradhan:2024a}, line and plasma broadening~\cite{Krief:2016a, Pradhan:2024b}, and ion-ion correlations~\cite{Krief:2018a}, have either been disputed or account for at most part of this discrepancy~\cite{Blancard:2016a, Iglesias:2017a, Delahaye:2021a}. A method that systematically controls basis-truncation and electron-correlation errors would help resolve it.

Solar opacity is also especially sensitive to oxygen, an abundant element that retains bound electrons at temperatures near the base of the convection zone~\cite{Magg:2022a, Bailey:2025a}. In contrast to iron, oxygen retains only 0--2 bound electrons at these conditions, so its atomic structure is simple, and its opacity is instead sensitive to the ionization balance and to continuum lowering, the process by which bound levels are delocalized by the surrounding plasma and merge into the continuum~\cite{Ciricosta:2012a, Hoarty:2013a}. Bailey \emph{et al.}~\cite{Bailey:2025a} recently reported the first oxygen opacity measurements in these high-energy-density regimes at the Z facility, in which the bound-free opacity agrees with existing models, while discrepancies appear near the hydrogen-like photoionization threshold and in individual lines. Independent excited-state~\cite{Starrett:2024a} and $R$-matrix~\cite{Chari:2026a} calculations also differ from standard opacity tables~\cite{Iglesias:1996a, Badnell:2005a, Blancard:2012a, Colgan:2016a} and measurements at the National Ignition Facility~\cite{Mayes:2025a}.

At conditions near the base of the convection zone, super-transition-array calculations attribute over 56\% of the opacity to iron and oxygen alone, with the next largest contributors being neon and magnesium~\cite{Krief:2016b}. However, to the best of our knowledge, laboratory opacity measurements of neon and magnesium at these conditions have not yet been performed, and thus model predictions, when they differ, cannot be compared in the same way. As the abundance and opacity contributions of species continue to decrease, errors in predictions enter the resulting solar opacity spectra with correspondingly small weight. Iron and oxygen are therefore the two elements for which a controlled calculation would have the largest effect on the solar model and can be compared directly with measurements.

Calculating opacities under these extreme conditions is fundamentally a many-body electronic spectroscopy problem.  At temperatures near the base of the solar convection zone, iron atoms in the plasma become highly ionized, centering around Fe \textsc{xviii} (Fe$^{17+}$)~\cite{Nagayama:2019a}, with a combinatorial number of accessible electronic configurations, each of which has thousands of lines that are shifted~\cite{Thelen:2024a} and broadened~\cite{Krief:2016a} by the plasma. For oxygen, the effect is reversed. There are few bound electrons, but the measured lines depend on how the plasma shifts, broadens, and delocalizes the bound levels, which is a many-body effect. Direct finite-temperature Kohn-Sham methods become prohibitive as the number of partially occupied orbitals increases with temperature~\cite{Cytter:2018a, White:2020a}, with accuracy limited by the exchange-correlation approximation~\cite{Dornheim:2018a, Bonitz:2020a}. Production-level classical codes must therefore truncate the space of configurations, either via configuration averaging or average-atom models~\cite{BarShalom:1989a, Pain:2021a}. Both approaches introduce uncontrolled errors that depend upon the specific configurations included~\cite{Colgan:2016a, Turck:2016a, Piron:2024a}, which motivates an approach that bounds the basis-truncation and electron-correlation errors separately. This difficulty is not unique to stellar interiors. In fact, related combinations of partial ionization, strong coupling, and high temperatures define the broader class of warm dense matter, relevant to inertial confinement fusion and X-ray free-electron laser experiments~\cite{Vorberger:2026a}. While the solar conditions studied here are weakly coupled and nondegenerate, \emph{i.e.}, hot dense plasmas, the quantum algorithm we introduce does not rely on this.

\begin{figure}[t]
    \includegraphics[width=\textwidth]{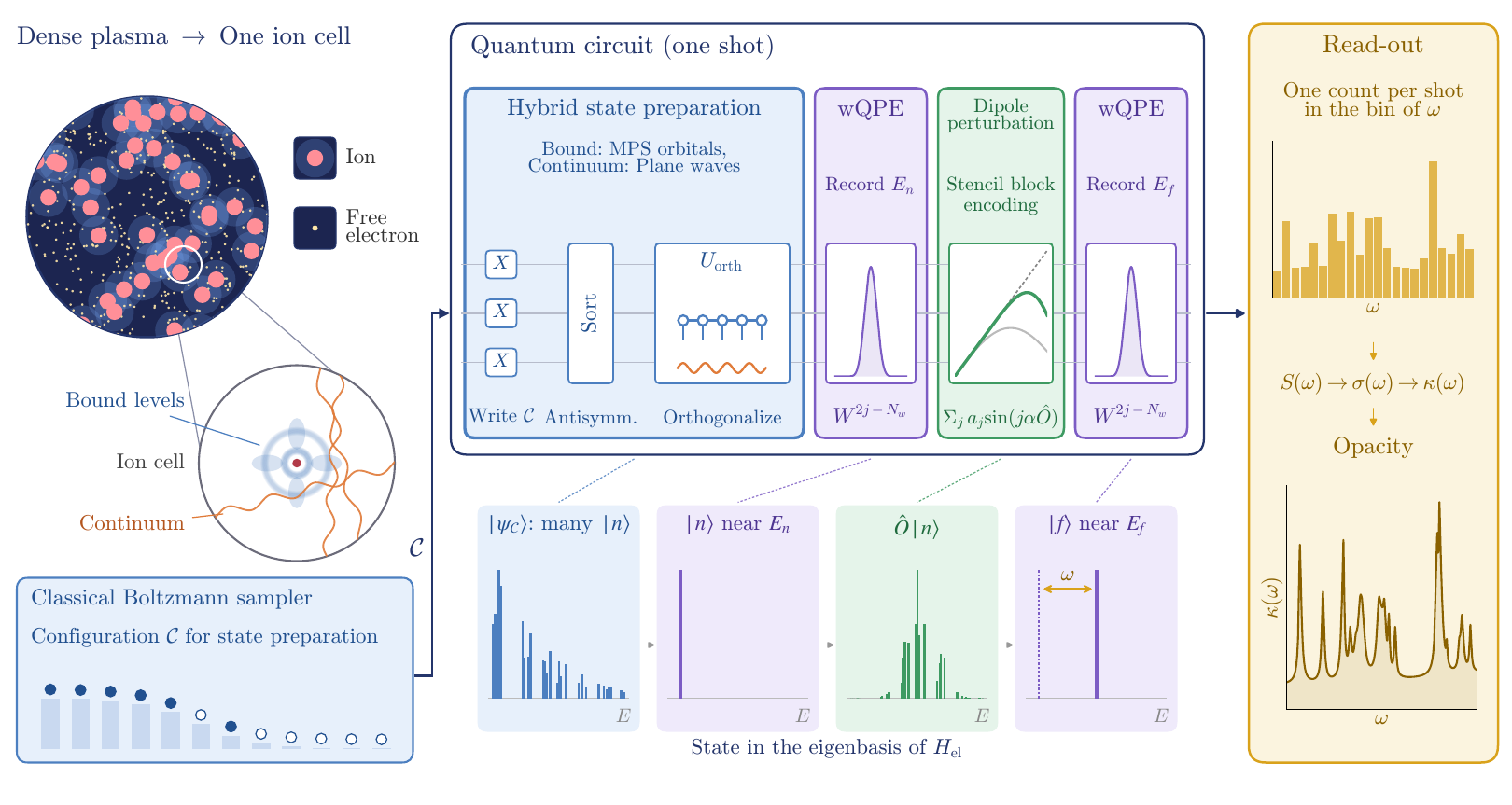}
    \caption{End-to-end workflow for calculating radiative opacities. The dense plasma is mapped to an average-atom model~\cite{Feynman:1949a} in which the system reduces to a single ion in a Wigner-Seitz sphere with neighboring ions absorbed into a static background. The electrons partition into bound and continuum orbitals, a partition that we exploit in state preparation. First, a classical average-atom code~\cite{Callow:2022a,Callow:2022b} solves the Mermin-Kohn-Sham equations~\cite{Kohn:1965a, Mermin:1965a} in the ion sphere to obtain the converged orbital wavefunctions. In our hybrid state preparation, a configuration $\mathcal{C}$ is sampled independently from a Boltzmann distribution; we then partition the electron levels into bound and continuum sets, load the bound orbitals via the MPS state preparation of Ref.~\cite{Huggins:2025a}, generalized to grid-based orbitals, and load the continuum orbitals as orthogonalized plane waves~\cite{Herring:1940a}. Next, the thermal reference state of the configuration $|\psi_\mathcal{C}\rangle$ is projected onto an eigenstate $|n\rangle$ of the electronic Hamiltonian $H_\text{el}$ using windowed quantum phase estimation (wQPE)~\cite{Sakuma:2026a, Kristjuhan:2026a}, which records its energy $E_n$. We then apply the dipole operator via the stencil block encoding before projecting the dipole-perturbed state onto a final energy eigenstate $|f\rangle$. Classically computing the transition frequency $\omega=E_f-E_n$, we construct a frequency histogram over all sampled configurations, from which we compute the frequency-resolved dipole strength $S(\omega)$, and from it the cross section $\sigma(\omega)$ and opacity $\kappa(\omega)$.}
    \label{fig:hero_figure}
\end{figure}

Classical simulations such as Ref.~\cite{Gill:2021a} compute average-atom opacities via linear-response time-dependent density functional theory (TDDFT), \emph{i.e.}, the same dipole-response function targeted here, and find that channel mixing does not increase the quasi-continuum opacity enough to resolve the discrepancy. Because TDDFT inherits the exchange-correlation approximation, this result motivates a method that treats electron correlations systematically. Other related studies include the superconfiguration treatment of Ref.~\cite{Gill:2023a}, in which each superconfiguration is not an electronic configuration but a Boltzmann-weighted statistical mixture of configurations sharing the same occupations of groups of nearby subshells. This grouping is consistent with the bound- and continuum-electron partition in our hybrid state preparation. Alternatively, Ref.~\cite{Starrett:2016a} develops a Kubo-Greenwood (current-response) approach for average-atom models, applied to conductivity.

Recently, a quantum algorithm was proposed for calculating astrophysical opacities. Pathak \emph{et al.}~\cite{Pathak:2026a} formulate the opacity simulation to mirror the transmission measurements made at the Z facility~\cite{Bailey:2015a}. An explicit photon wavepacket is scattered off an average atom and the mode-resolved transmission is measured. Computationally, this takes the form of a light-matter scattering interaction via time-evolving the semirelativistic Pauli-Fierz Hamiltonian~\cite{Hiroshima:2002a, Spohn:2004a, Mukhopadhyay:2024a} with first-quantized electrons and a second-quantized photon field.
This framework offers a conceptual advantage in that the quantized photon field is natively able to capture multiphoton processes and intensity-dependent physics, although we note that the Hamiltonian actually simulated in Ref.~\cite{Pathak:2026a} retains only the paramagnetic coupling, neglecting contributions from the diamagnetic and Zeeman terms. Using state-of-the-art techniques such as interaction-picture evolution~\cite{Low:2019a}, a new block encoding of the paramagnetic coupling, and optimized first-quantized electronic propagators developed for stopping-power calculations in inertial confinement fusion~\cite{Rubin:2024a}, the authors provide a framework that is also computationally promising. However, the resources reported in Ref.~\cite{Pathak:2026a} fall well beyond the expectations of practical quantum computation.

Here, we propose an alternative quantum algorithm based on the linear-response (Fermi golden rule) formulation of absorption spectroscopy, and optimize each of its subroutines to reduce its resource requirements. Rather than tracking the dynamical light-matter interactions with allocated electron and photon registers, we apply the dipole operator of a weak classical field to an eigenstate-resolved thermal reference state of the average atom and measure the transition frequencies with phase estimation. The end-to-end algorithmic workflow is summarized in Fig.~\ref{fig:hero_figure}. This approach is most closely related to the real-time time-dependent density functional theory approaches to computing absorption spectra~\cite{Yabana:1996a, Lopata:2012a}, and extensions have recently been developed for fault-tolerant quantum computers in the context of X-ray absorption spectroscopy~\cite{Fomichev:2024a,Fomichev:2025a} and electron energy-loss spectroscopy~\cite{Kunitsa:2025a}.

Three results follow from this choice. First, the linear-response formulation removes more than just the photon register; it removes the photon-coefficient lookup table, the dominant classical data loading inside the block encoding and time evolution. In Ref.~\cite{Pathak:2026a}, the photon-mode coefficients are loaded from a lookup table inside the block encoding, whereas the electronic coefficients are computed by in-place arithmetic. Classical data are still loaded during state preparation, but this cost is external to the qubitized walk operator, and thus is not multiplied by the number of time steps. Second, this formulation also reduces the size of the simulation cell, as we no longer need to simulate a wavepacket at the target spectral resolution. However, at fixed grid spacing, this volume reduction changes the query complexity only weakly. The one-norms of the electronic Hamiltonian depend on the cell volume $\Omega$ and the number of qubits $n_p$ per one-dimensional particle register only through the grid spacing $\Delta=L/2^{n_p}$ with $L=\Omega^{1/3}$. Therefore, reducing the volume at fixed grid spacing only reduces qubit counts logarithmically, and the volume enters the gate complexity in the block encoding only through the $n_p$-bit arithmetic, which is also logarithmic in the volume. Where the cell volume does enter is in state preparation, whose runtime depends on the number of grid points, and we present an improved protocol here. Namely, we introduce a hybrid state-preparation algorithm that loads the bound orbitals in a fixed set $\mathcal{P}$ as plane-wave matrix product states (MPS) and the continuum electrons as Boltzmann-sampled plane waves orthogonalized to $\mathcal{P}$. Third, both formulations incur the cost of resolving the $0.1$~\AA~linewidths. In the fully quantized setting, resolution is improved by increasing the simulation cell length and, by the energy-time uncertainty relation, the interaction time, while in the linear-response formulation, it is improved by increasing the effective evolution time in phase estimation. In summary, the algorithm we describe here offers a state preparation whose proven cost is polylogarithmic rather than linear in the number of grid points, a cheaper block-encoding oracle, and a reduced circuit depth per shot.

This paper is organized as follows: in Sec.~\ref{sec:opacity}, we present the linear-response formalism for calculating opacities. Sec.~\ref{sec:quantum_algorithm} then presents the quantum algorithm to calculate radiative opacities in hot dense plasmas, first introducing our hybrid state-preparation protocol to prepare an eigenstate-resolved thermal reference (Sec.~\ref{subsec:initial_state_prep}), then applying the dipole perturbation with the stencil block encoding (Sec.~\ref{subsec:dipole_state}), and finally measuring the dipole-induced transition energy (Sec.~\ref{subsec:observable_estimation}). We then apply our quantum algorithm in Sec.~\ref{sec:Applications} to the radiative opacity of iron (Sec.~\ref{sec:iron_app}) and oxygen (Sec.~\ref{sec:oxygen_app}) at the conditions of the Z facility experiments, and estimate the quantum resource requirements using the PennyLane software platform~\cite{Bergholm:2018a}. Sec.~\ref{sec:conclusion} summarizes and presents future research directions.

\section{Linear-Response Formulation of Opacity in Hot Dense Plasmas}
\label{sec:opacity}

As in Ref.~\cite{Pathak:2026a}, we use the \emph{average-atom} model, which reduces the full plasma to a single ion in a neutral simulation cell. The plasma of ions with nuclear charge $Z$ is partitioned into Wigner-Seitz spheres of radius $R_\text{ws}$, each with exactly $Z$ electrons to ensure charge neutrality.

The Wigner-Seitz radius is fixed by the \emph{total} electron density $\rho_e$ via
\begin{equation}
    \frac{4\pi \rho_e}{3}R_\text{ws}^3=Z\,,
    \label{eq:wigner-seitz}
\end{equation}
and is not a convergence parameter. This sphere is then volume-matched to a cubic cell of volume $\Omega$ and discretized on $N=2^{3n_p}$ points, where $n_p$ is the number of qubits storing one Cartesian momentum component. The grid spacing is then $\Delta=L/2^{n_p}$ with $L=\Omega^{1/3}$ the cell length. Note that the Wigner-Seitz sphere is different from the cubic simulation grid. The single-particle orbitals are computed by the classical average-atom solver inside the sphere and then periodized onto the volume-matched cube for quantum simulation.

The average-atom model adopted here is justified by the physical conditions of the plasma near the base of the solar convection zone, rather than being imposed for computational simplicity. At the relevant temperatures and densities, the Coulomb coupling parameter satisfies
\begin{equation}
    \Gamma_{ee}=\left(\frac{4\pi \rho_f}{3}\right)^{1/3}\frac{e^2}{k_BT}\ll 1\,,
\end{equation}
where $\rho_f=Z^*/\Omega$ is the free-electron density and $Z^*$ is the mean ionization, which characterizes the average number of electrons occupying continuum states in the converged average-atom solution. The parameter $\Gamma_{ee}$ expresses the ratio of the mean Coulomb energy of neighboring free electrons to their thermal energy, such that $\Gamma_{ee}\ll 1$ indicates the system is weakly coupled. Likewise, the dimensionless degeneracy parameter satisfies
\begin{equation}
    \Theta= \frac{k_B T}{E_F} = \frac{2k_BT}{(3\pi^2 \rho_f)^{2/3}}\gg 1\,,
\end{equation}
where $\Theta$ expresses the ratio of the thermal energy $k_B T$ to the Fermi energy $E_F$ of a free electron gas in atomic units. Because $\Theta \gg 1$, the plasma is nondegenerate and classical thermal fluctuations dominate over Pauli exclusion. A mean-field treatment of the continuum is thus controlled, as the leading corrections beyond mean field scale as $\mathcal{O}(\Gamma_{ee}^{3/2})$ and $\mathcal{O}(\Theta_{\phantom{ee}}^{-3/2})$~\cite{Ichimaru:1982a}. The Debye length of the free electrons alone is $\lambda_D = \sqrt{k_BT/4 \pi \rho_f}$ in atomic units, the radius of the ``sphere of influence'' of the electron before its charge is screened. This is comparable to the Wigner-Seitz radius. Therefore, the overall electron screening is weak on the scale of a single ion sphere. Once the ions, which carry charge $Z^*$, are included, the total Debye length becomes smaller than $R_{\text{ws}}$, corresponding to the ion-sphere limit~\cite{Stewart:1966a}, justifying a neutral ion sphere as the appropriate simulation cell, as is standard~\cite{Liberman:1979a}. Finally, since the ions themselves are moderately coupled and move slowly on electronic time scales, we may treat neighboring ions as a static neutralizing background.

In a linear-response formulation of the opacity, we can make use of the quantum algorithm primitives developed for computing absorption spectra in Refs.~\cite{Fomichev:2024a, Fomichev:2025a}. The trade-off is that we eliminate multiphoton and nonlinear processes, which are inherent to fully quantized frameworks. However, Ref.~\cite{Pathak:2026a} constrains its field strengths to regimes in which nonlinear effects are negligible, and the two-photon processes, proposed as a candidate for resolving the discrepancy~\cite{More:2017a}, were later shown not to recover the missing opacity~\cite{Kruse:2019a, Kruse:2021a}. We also defer relativistic effects to future work. These, however, are not expected to account for the reported discrepancy either, as calculations with relativistic Hamiltonians show the same disagreement with the Z facility measurements~\cite{Delahaye:2021a, Gill:2024a}.

The opacity, in this formulation, is computed \emph{indirectly} from the dipole response of the electrons, in contrast to \emph{directly} from the photon transmission probability~\cite{Pathak:2026a}. This allows us to fully eliminate the photon register and simulate only the electronic Hamiltonian
\begin{equation}
    H_\text{el}=\sum_{i=1}^{\eta}\Bigg[\underbrace{\frac{\bm{p}_i^2}{2}\vphantom{\frac{1}{2}\sum_{j\neq i=1}^{\eta} \frac{1}{|\bm{r}_i-\bm{r}_j|}}}_T-\underbrace{\frac{Z}{|\bm{r}_i|}\vphantom{\frac{1}{2}\sum_{j\neq i=1}^{\eta} \frac{1}{|\bm{r}_i-\bm{r}_j|}}}_{U}+\underbrace{\frac{1}{2}\sum_{j\neq i=1}^{\eta} \frac{1}{|\bm{r}_i-\bm{r}_j|}}_V\Bigg]
    \label{eq:electronic_Hamiltonian}
\end{equation}
in first quantization.

The zero-temperature dipole strength spectrum in the length gauge can be written for the ground state $|\psi_0\rangle$ of the Hamiltonian $H_\text{el}$ as
\begin{equation}
    S^X(\omega)=\sum_n |\langle n|\hat{X}|\psi_0\rangle|^2 \delta(\omega-(E_n-E_0))\,,
    \label{eq:dipole_strength_X}
\end{equation}
where $\hat{X}=\sum_k\hat{x}_k$ is the total position operator and $|n\rangle$ are eigenstates of $H_\text{el}$ with eigenvalues $E_n$. In this case, the zeroth and first moments
\begin{equation}
    \int_{-\infty}^\infty S^X(\omega)d\omega =\|\hat{X}|\psi_0\rangle\|^2\,, \qquad \int_0^\infty 2\omega S^X(\omega)d\omega=\eta\,,
\end{equation}
offer convenient verifications of the full end-to-end algorithm. Alternatively, we could choose to work in the velocity gauge, replacing $\hat{X}$ with the total momentum operator $\hat{P}=-i[\hat{X},H_\text{el}]=\sum_k\hat{p}_k$. The dipole strengths are conveniently related by
\begin{equation}
    S^P(\omega)=\omega^2 S^X(\omega)\,.
    \label{eq:P_to_X}
\end{equation}
We discuss both gauges as there is a computational tradeoff involved. The velocity gauge has the benefit of being periodic on the torus and is diagonal in the plane-wave basis of Ref.~\cite{Su:2021a}, while the length gauge carries a nonphysical discontinuity at the boundaries~\cite{Resta:1998a} and must be artificially windowed to be made periodic. The drawback of the velocity gauge is that nonlocal potentials, such as those introduced for pseudization, require additional commutator terms to ensure gauge equivalence.

Eqs.~\eqref{eq:dipole_strength_X}--\eqref{eq:P_to_X} assume an exact eigenstate and zero broadening. More generally, one can use the regularized Green's function 
\begin{equation}
    S_\gamma^X(\omega)=-\frac{1}{\pi}\text{Im}\langle\psi_i|\hat{X}(\omega+E_i-H_\text{el}+i\gamma)^{-1}\hat{X}|\psi_i\rangle
    \label{eq:regularized_greens_function}
\end{equation}
that holds for any reference state. For an exact eigenstate, $S_\gamma^X(\omega)$ is Eq.~\eqref{eq:dipole_strength_X} convolved with a Lorentzian of half-width $\gamma$, which recovers Eq.~\eqref{eq:dipole_strength_X} in the limit $\gamma\to 0$. For a reference state that is not an eigenstate, $E_i=\langle \psi_i|H_\text{el}|\psi_i\rangle$ is only a mean energy with respect to the reference $|\psi_i\rangle$, and peaks are shifted and broadened according to the energy spread of $|\psi_i\rangle$. Broadening alone does not eliminate this error. We therefore project $|\psi_i\rangle$ into a window near energy eigenstates with windowed quantum phase estimation (wQPE)~\cite{Sakuma:2026a, Kristjuhan:2026a} before the dipole is applied, such that every sampled transition is referenced to an eigenvalue $E_n$, rather than to the mean energy $E_i$. Instead of measuring the Green's function via a Hadamard test in the standard time-series analysis~\cite{Somma:2019a}, we sample transition energies $\omega=E_f-E_n$ directly. The resulting histogram estimates the thermal dipole strength at the resolution $\delta\omega$ of the phase estimation.

From the estimated dipole strength $S^X(\omega)$, we obtain the photoabsorption cross section
\begin{equation}
    \sigma(\omega)=\frac{4\pi^2 \omega}{c}S^X(\omega)\,,
    \label{eq:cross-section}
\end{equation}
where, for an isotropic ensemble, $S^X(\omega)$ is the dipole strength along a single axis.
From this, we can calculate the frequency-resolved opacity coefficient using the known ion and mass densities of the material:
\begin{equation}
    \kappa(\omega)=\frac{\rho_i}{\rho}\left(1-e^{-\beta\omega}\right)\sigma(\omega)\,,
    \label{eq:opacity}
\end{equation}
where the additional Boltzmann factor applies a small correction accounting for stimulated emission in local thermodynamic equilibrium.

\section{Quantum Algorithm for Computing Opacity}
\label{sec:quantum_algorithm}

Before describing our linear-response quantum algorithm for computing radiative opacities, we first define the electronic Hamiltonian of Eq.~\eqref{eq:electronic_Hamiltonian} in the first-quantized plane-wave basis of Ref.~\cite{Su:2021a}.
Each of the $\eta$ electrons is stored in three signed $n_p$-qubit registers hosting integer components of its momentum $\bm{p}\in\mathbb{G}=[-2^{n_p-1}+1,2^{{n_p}-1}-1]^3$, with $\bm{k}_{\bm{p}}=2\pi\bm{p}/L$. The system register thus has $3\eta n_p$ qubits. In this basis, the three Hamiltonian terms of Eq.~\eqref{eq:electronic_Hamiltonian} are
\begin{align}
    T&=\sum_{j=1}^\eta \sum_{\bm{p}\in\mathbb{G}}\frac{\|\bm{k}_{\bm{p}}\|^2}{2}|\bm{p}\rangle\langle\bm{p}|_j\,, \\
    U&=-\frac{4\pi Z}{\Omega}\sum_{j=1}^\eta\sum_{\bm{p}\in\mathbb{G}}\sum_{\boldsymbol{\nu}\in\mathbb{G}_0}\frac{1}{\|\bm{k}_{\boldsymbol{\nu}}\|^2}|\bm{p}+\boldsymbol{\nu}\rangle\langle \bm{p}|_j\,, \\
    V&= \frac{2\pi}{\Omega}\sum_{i\neq j=1}^\eta \sum_{\bm{p},\bm{q}\in\mathbb{G}}\sum_{\boldsymbol{\nu}\in\mathbb{G}_0}\frac{1}{\|\bm{k}_{\boldsymbol{\nu}}\|^2} |\bm{p}+\boldsymbol{\nu}\rangle\langle \bm{p}|_i |\bm{q}-\boldsymbol{\nu}\rangle\langle \bm{q}|_j\,,
\end{align}
where $\mathbb{G}_0=\{\bm{p}-\bm{q}:\bm{p},\bm{q}\in\mathbb{G}\}\setminus \{\bm{0}\}$ is the set of nonzero momentum transfers and terms with $\bm{p}+\boldsymbol{\nu},\:\bm{q}-\boldsymbol{\nu}\notin\mathbb{G}$ are dropped. The kinetic term $T$ is diagonal while the one-body and two-body interactions $U$ and $V$ shift momenta by $\pm\boldsymbol{\nu}$ and can be implemented straightforwardly via in-place quantum arithmetic. The associated one-norms are~\cite{Su:2021a}
\begin{equation}
    \lambda_T=\frac{3\pi^2\eta}{2\Delta^2}\,,\qquad \lambda_U=\frac{\eta Z}{\pi L}\lambda_\nu\,, \qquad \lambda_V=\frac{\eta(\eta-1)}{2\pi L}\lambda_\nu\,,
    \label{eq:one-norms_general}
\end{equation}
with $\lambda_\nu=\sum_{\boldsymbol{\nu}\in\mathbb{G}_0}\|\boldsymbol{\nu}\|^{-2}$. Since the average-atom model simulates a single nucleus, the general sum over nuclei reduces to a single term, and since the nucleus is fixed at the origin, the structure factor $e^{-i\bm{k}_{\boldsymbol{\nu}}\cdot\bm{R}}$ becomes trivial. In this basis, the total momentum $\hat{P}$ is diagonal and the total position $\hat{X}$ is diagonalized via a Fourier transform.

The typical approach in the linear-response formulation of X-ray absorption spectroscopy~\cite{Fomichev:2024a, Fomichev:2025a} or electron energy-loss spectroscopy~\cite{Kunitsa:2025a} is to prepare the (zero-temperature) reference state, apply the perturbation, and measure the Green's function. This is accomplished by measuring $G(t)=\bra{\chi} e^{-i(H_\text{el}-E_\mathcal{C})t}|\chi\rangle$ via a Hadamard test, where $|\chi\rangle=\hat{O}|\psi_\mathcal{C}\rangle/\|\hat{O}|\psi_\mathcal{C}\rangle\|$ is the state after applying the dipole perturbation $\hat{O}\in\{\hat{X},\hat{P}\}$ to the initial reference $|\psi_\mathcal{C}\rangle$, and $E_\mathcal{C}=\langle\psi_\mathcal{C}|H_\text{el}|\psi_\mathcal{C}\rangle$ is the classically computed mean energy of a configuration $\mathcal{C}$. For zero-temperature spectroscopy~\cite{Fomichev:2024a, Fomichev:2025a, Kunitsa:2025a}, the reference is the ground state, $|\psi_\mathcal{C}\rangle\to|\psi_0\rangle$, such that $|\chi_0\rangle=\hat{O}|\psi_0\rangle/\|\hat{O}|\psi_0\rangle\|$ is the dipole-perturbed ground state, $E_\mathcal{C}\to E_0$, and the Fourier transform of $G(t)$ gives the dipole strength of Eq.~\eqref{eq:dipole_strength_X} up to normalization. Another approach is to perform a Fourier transform and measure $G(\omega)$ directly on the quantum computer, though this requires a polynomial approximation of $1/x$ applied to the block encoding of $H_\text{el}$ to implement the resolvent $(\omega-H_\text{el}+i\gamma)^{-1}$, a costly subroutine.

\begin{figure}
    \includegraphics[width=\textwidth]{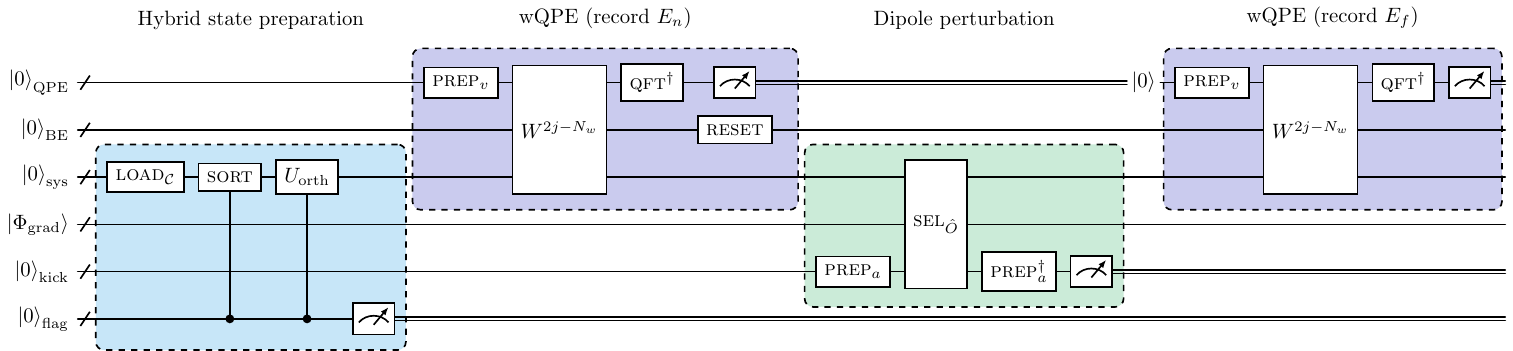}
    \caption{End-to-end quantum circuit for measuring a single frequency $\omega=E_f-E_n$. The sampled configuration $\mathcal{C}$ is prepared via our hybrid state preparation (Sec.~\ref{subsubsec:Thermal_state}), with bound electronic levels loaded as an MPS and continuum levels as orthogonalized plane waves. The state is projected onto an eigenstate $|n\rangle$ of $H_\text{el}$ via windowed quantum phase estimation (wQPE)~\cite{Sakuma:2026a, Kristjuhan:2026a} using the qubitized walk operator $W$, and its energy $E_n$ is recorded (Sec.~\ref{subsubsec:wQPE}). The dipole operator $\hat{O}$ is applied to $|n\rangle$ with the stencil block encoding (Sec.~\ref{subsec:dipole_state}) before a second application of wQPE measures the final energy $E_f$ of the dipole-perturbed state. The transition energy $\omega=E_f-E_n$ is recorded in a bin. Repeating this circuit for various configurations $\mathcal{C}$ constructs a frequency histogram that estimates the dipole strength, which is then used to compute the opacity.} 
    \label{fig:full_circuit}
\end{figure}

Here, we propose an alternative algorithm based on wQPE~\cite{Sakuma:2026a, Kristjuhan:2026a}. At a high level, we begin by preparing the antisymmetrized and orthogonalized thermal reference state $|\psi_\mathcal{C}\rangle$ for a sampled configuration $\mathcal{C}$ using the hybrid state preparation protocol introduced in Sec.~\ref{subsubsec:Thermal_state}. The reference state is then projected into an eigenspace of width $\delta\omega$ around an eigenstate $|n\rangle$ of $H_\text{el}$ using wQPE, and the initial energy $E_n$ is recorded as described in Sec.~\ref{subsubsec:wQPE}. The dipole operator $\hat{O}$ is then applied to the eigenstate-resolved initial state $|n\rangle$ with the stencil block encoding derived in Sec.~\ref{subsec:dipole_state}. Finally, we perform a second application of wQPE on the dipole-perturbed state $|\chi\rangle$ to record the final energy $E_f$ and classically compute the transition frequency $\omega=E_f-E_n$ for the configuration $\mathcal{C}$. The associated quantum circuit is shown in Fig.~\ref{fig:full_circuit}.

We consider this approach for two reasons. First, at finite temperature the dipole strength is spread over many more transitions relative to zero-temperature applications~\cite{Fomichev:2024a, Fomichev:2025a, Kunitsa:2025a}, so each resolution element, \emph{i.e.}, a frequency bin $b=[\omega_b-\delta\omega/2,\omega_b+\delta\omega/2)$ centered at $\omega_b$ of width $\delta\omega$, carries a small fraction of the total strength. In particular, if a resolution element carries a fraction $a_\text{bin}$ of the total dipole strength, resolving it to a relative statistical error $\epsilon_\text{stat}$ requires $\mathcal{O}(a_\text{bin}^{-2}\epsilon_\text{stat}^{-2})$ shots. In contrast, a projective measurement counts events, requiring only $\mathcal{O}(a_\text{bin}^{-1}\epsilon_\text{stat}^{-2})$ shots. Second, the thermal reference state is not an eigenstate of $H_\text{el}$, nor is it close to an eigenstate, as its energy spread is typically much larger than the required resolution. This necessitates an eigenstate filter on the thermal reference state, but optimal eigenstate filters~\cite{Lin:2020b} have a prohibitively small success probability for such a broad energy distribution. Projecting our thermal reference onto an eigenstate of $H_\text{el}$ with wQPE has the same filtering effect but always succeeds and, moreover, does not depend on the particular eigenstate we project onto, since we only need the energy difference $\omega$ to compute the dipole strength.

Each shot draws a single configuration $\mathcal{C}$ and either fails (if the application of the dipole perturbation fails) or returns a frequency $\omega=E_f-E_n$. For each shot, the probability that $\omega$ falls within a particular frequency bin $b$ is
\begin{equation}
    p_b=\mathbb{E}_\mathcal{C}\sum_n |\langle n|\psi_\mathcal{C}\rangle|^2\sum_f \frac{|\langle f|f_s(\alpha \hat{O})|n\rangle|^2}{H_s^2}\mathbbm{1}[\omega\in b]=\frac{\alpha^2}{H_s^2}(1+B_\text{spec})S_b\,,
    \label{eq:prob_per_bin}
\end{equation}
where $f_s(\alpha\hat{O})/H_s$ is the operator applied by the stencil block encoding of the dipole perturbation $\hat{O}\in\{\hat{X},\hat{P}\}$, $\alpha$ is the strength of the phase kicks $e^{i\alpha\hat{O}}$ (see Sec.~\ref{subsec:dipole_state}), and $\mathbbm{1}[\cdot]$ is the indicator function. In the second equality,  $B_\text{spec}$ is the bias of the dipole perturbation (see Eq.~\eqref{eq:spec_bias}), and $S_b=\int_b S^{O}(\omega)d\omega$ is the dipole strength in a bin $b$. Each shot of the algorithm thus estimates the dipole strength over a bin, which is used to obtain the cross section and then the opacity. The mean Toffoli gate cost over all shots for the end-to-end simulation is
\begin{equation}
    C_\text{tot}=N_s\left[\frac{C_{\psi_\mathcal{C}}}{\bar{p}_\text{orth}}+C_\text{wQPE}+C_\text{dip}+p_\text{dip}C_\text{wQPE}\right]\,, \qquad N_s=\frac{1}{p_b^{\phantom{2}}\epsilon_\text{stat}^2}\,,
    \label{eq:Total_cost}
\end{equation}
where $C_{\psi_\mathcal{C}}$ is the cost of loading and antisymmetrizing the thermal reference state, $\bar{p}_\text{orth}$ the mean success probability of orthogonalizing it, $C_\text{wQPE}$ the cost of wQPE, $C_\text{dip}$ the cost of applying the stencil block encoding of the dipole perturbation, which succeeds with probability $p_\text{dip}$, and $\epsilon_\text{stat}$ the target relative statistical error on $S_b$ for a bin  of strength $S_b=\bar{S}\delta\omega$ with $\bar{S}$ the mean dipole strength over the spectral band. Importantly, Eq.~\eqref{eq:Total_cost} does not require sampling over time steps, and a failure in the orthogonalization requires repeating only the initial-state preparation. The worst-case bound on the cost of any single quantum circuit is
\begin{equation}
    C_s=C_{\psi_C}+2C_\text{wQPE}+C_\text{dip}\,,
\end{equation}
the length of the longest circuit, which we also report for comparison. We provide analytic resource estimates for each subroutine and evaluate costs using PennyLane~\cite{Bergholm:2018a}.

\subsection{Eigenstate-Resolved Initial State}
\label{subsec:initial_state_prep}

\subsubsection{Thermal Reference State}
\label{subsubsec:Thermal_state}

We employ a mean-field approach, as in Ref.~\cite{Pathak:2026a}, and classically solve the finite-temperature Mermin-Kohn-Sham equations~\cite{Kohn:1965a, Mermin:1965a} in a Wigner-Seitz sphere at the plasma temperature and electron density to obtain a set of orbitals with occupancies following the Fermi-Dirac distribution. We then sample configurations according to a Boltzmann distribution to obtain a classical thermal reference state, \emph{i.e.}, a classical mixture of Slater determinants. Each determinant is then loaded onto the quantum computer and wQPE projects it into a window near an eigenstate of $H_\text{el}$ and records that eigenstate's energy.

Existing first-quantized thermal-state preparation algorithms~\cite{Babbush:2023a, Rubin:2024a, Pathak:2026a} build each Slater determinant in second quantization using a series of Givens rotations and then map the resulting state to first quantization. This comes at a cost scaling linearly in the number of grid points as $\Theta(\eta N)$, and at small photon occupancy $\Lambda$, it can dominate the cost of the full simulation~\cite{Pathak:2026a}. To avoid this, we build on the first-quantized matrix-product-state (MPS) loading algorithm of Ref.~\cite{Huggins:2025a}. The amplitudes of our single-particle orbitals $\phi(\bm{p})=\langle \bm{p}|\phi\rangle$ on the cubic grid $\mathbb{G}$ are stored as an ordered bit string $x:=(p_x,p_y,p_z)=(x_1,\ldots,x_m)$ with $x_c\in\{0,1\}$ and $m=3n_p$. A \emph{tensorization} of $\phi$ is then the order-$m$ tensor $T^{x_1\cdots x_m}=\phi(\bm{p}(x_1,\ldots,x_m))$~\cite{Huggins:2025a}. Any order-$m$ tensor $T$ can be written exactly as an MPS:
\begin{equation}
    T^{x_1\cdots x_m}=A_{x_1}^{[1]}A_{x_2}^{[2]}\cdots A_{x_m}^{[m]}\,,\qquad A_{x_c}^{[c]}\in\mathbb{C}^{M_{c-1}\times M_c}\,,
\end{equation}
where each orbital amplitude is encoded as a product of matrices $A$. The smallest bond dimension $M_c$ for which this identity holds is the Schmidt rank of $T$ across a cut between qubits $c$ and $c+1$, \emph{i.e.}, the rank of the $2^c\times 2^{m-c}$ matrix obtained by reshaping $T$. The full bond dimension of the MPS is then $M=\max_c M_c$. Truncating each cut to its largest singular values gives a compressed MPS whose squared error is bounded by the sum of the discarded squared singular values over all cuts~\cite{Oseledets:2011a}. The bond dimension $M$ is thus a property of the orbital and qubit ordering only, and determines the MPS state-loading cost of Ref.~\cite{Huggins:2025a}.

Ref.~\cite{Huggins:2025a} shows that, by mapping a molecular orbital from a localized Gaussian basis to an MPS and then compiling the MPS to a quantum circuit via standard synthesis techniques~\cite{Schon:2005a}, the cost of the state-preparation algorithm scales only logarithmically in $N$ and polynomially in $M$, as $\tilde{\mathcal{O}}(\eta^2 M^{3/2}\log N)$. The orbitals of each of the $\eta$ electrons are then loaded independently on the electron registers in first quantization according to Ref.~\cite{Huggins:2025a}.

As written, Ref.~\cite{Huggins:2025a} takes the coefficients of each orbital in a Gaussian basis as input. Two problems arise for our particular applications. First, at these temperatures, a Gaussian basis is ill-suited to the continuum physics of the system, in which most electrons are unbound; instead, we obtain the orbitals from a grid-based radial solver~\cite{Callow:2022a, Callow:2022b} and transform them into the plane-wave basis of the simulation. Second, the bound on the bond dimension that we derive in App.~\ref{app:plane-wave-MPS} grows only logarithmically in the grid size $N$ for bound states, but the number of Gaussians it requires grows as $\Omega(2^{n_p})$ for continuum states, which oscillate over the full Wigner-Seitz sphere, so the construction no longer guarantees the polylogarithmic scaling that motivated the MPS algorithm. However, since this analytic bound can be loose in practice, we allow near-threshold compact continuum resonances to be included with the bound orbitals loaded as an MPS as needed (see Eq.~\eqref{eq:partition}). These problems motivate the particular hybrid state-preparation algorithm described below.

Since the average atom is spherically symmetric, the Mermin-Kohn-Sham equations factorize in angular momentum and the radial degree of freedom. For each angular momentum channel, a classical solver, such as \texttt{atoMEC}~\cite{Callow:2022a, Callow:2022b}, numerically solves the radial equation on a uniform grid in the transformed coordinate $x=\ln r$ or $x=\sqrt{r}$ such that grid points are more heavily concentrated at the origin near the nucleus. For our applications in Sec.~\ref{sec:Applications}, we employ a square-root grid on the interval $r\in[10^{-6}a_0,R_\text{ws}]$. The output is a set of numerically converged parameters approximating the finite-temperature equilibrium state of the average atom. This includes a set of orbitals $\phi_{nlm}=R_{nl}(r)Y_{lm}(\hat{r})$ evaluated on that mesh, indexed by the principal quantum number $n>l$, orbital angular momentum $l\in\{0,1,2,\ldots\}$, and magnetic quantum number $m\in[-l,l]$. In atomic units, $R_{nl}(r)=u_{nl}(r)/r$, with $u_{nl}(r)$ the solution to the radial Kohn-Sham equation,
\begin{equation}
    \left[-\frac{1}{2}\frac{d^2}{dr^2}+\frac{l(l+1)}{2r^2}+v(r)\right]u_{nl}(r)=\varepsilon_{nl}u_{nl}(r)\,,
\end{equation}
for Kohn-Sham potential $v(r)$, with converged energy eigenvalues $\varepsilon_{nl}$. The real spherical harmonics are
\begin{equation}
    Y_{lm}(\theta,\varphi)=\begin{cases}
        \sqrt{2}N_{l|m|} P_l^{|m|}(\cos\theta)\sin(|m|\varphi) & m<0 \\
        N_{l0}P_l^0(\cos\theta) & m=0 \\
        \sqrt{2}N_{lm}P_l^m(\cos\theta)\cos(m\varphi) & m>0
    \end{cases}\,,\qquad N_{lm}=\sqrt{\frac{(2l+1)(l-m)!}{4\pi(l+m)!}}\,,
\end{equation}
with $P_l^m$ the associated Legendre polynomials. 

With the energy eigenvalues and occupations from the classical solver, we can partition the set of electronic levels. Of the $\eta$ electrons, a subset $\eta_b$ of them occupy \emph{bound} levels while the remaining $\eta_f$ occupy \emph{free} continuum levels. The classical solver only determines the mean occupations $f_{nl}$ of these levels. The specific numbers of $\eta_b$ and $\eta_f$ electrons will vary across configurations, though the partition of electronic levels depends only on the input parameters, and thus remains fixed over all configurations. For the partition, we define the set
\begin{equation}
    \mathcal{P}=(\mathcal{B}\setminus\mathcal{E})\cup\mathcal{R}\,,\qquad \mathcal{B}=\{(n,l,m):\varepsilon_{nl}<\varepsilon_\text{cut}\}\,,\qquad \mathcal{E}=\{(n,l,m)\in\mathcal{B}: f_{nl}<f_\text{cut}\}\,,
    \label{eq:partition}
\end{equation}
with $\varepsilon_\text{cut}$ and $f_\text{cut}$ user-chosen parameters. Here, $\mathcal{B}$ corresponds to the set of levels with energies below $\varepsilon_\text{cut}$, but depending on the numerically converged parameters for a particular problem, we can optionally optimize the partitioning for efficiency and accuracy. Each level $(n,l,m)$ contributes two spin-orbitals, and for occupations $f_{nl}<f_\text{cut}$, a subset $\mathcal{E}\subseteq \mathcal{B}$ of bound states can be excluded, reducing the cost of the MPS state-loading algorithm. An excluded level is then occupied only through the continuum electrons, and the resulting error is of order $f_{nl}$ per excluded spin-orbital. Additionally, any set $\mathcal{R}$ of continuum resonances that carry dominant spatial localizations can be included in the set $\mathcal{P}$ to improve accuracy. Both $\mathcal{E}$ and $\mathcal{R}$ must contain all $2l+1$ magnetic levels of each subshell such that the sampled ensemble remains isotropic. As a baseline, we can always consider $\mathcal{P}=\mathcal{B}$ and numerically verify convergence. We note that $\mathcal{P}$ is fixed once by the classical solver and is consistent across all sampled configurations, including levels that may be empty in a particular configuration. These levels still enter the state-loading algorithm since every continuum electron must remain orthogonal to all levels in $\mathcal{P}$.

For each level $\tau\equiv(n,l,m)\in\mathcal{P}$, we then classically compute the spherical Fourier-Bessel transform of the orbitals $\phi_\tau(\bm{r})$ on a one-dimensional mesh $k\in[0,\sqrt{3}K]$ for maximum per-axis momentum $K=2^{n_p-1}\Delta k=\pi 2^{n_p}/L$. The resulting wavefunction factorizes as
\begin{equation}
    \tilde{\phi}_\tau(\bm{k})=\frac{4\pi}{\sqrt{\Omega}}(-i)^l A_{nl}(k)S_{lm}(\bm{k})\,,
    \label{eq:Fourier-Bessel_wave}
\end{equation}
where
\begin{equation}
    A_{nl}(k)=\frac{1}{k^l}\int_0^{R_\text{ws}}R_{nl}(r)j_l(kr)r^2\: dr
\end{equation}
is the radial overlap modified by $k^{-l}$ and $j_l(kr)$ is the spherical Bessel function of order $l$. Modifying by $k^{-l}$ ensures that $j_l(kr)/k^l$ is even in $k$ such that $A_{nl}(k)$ is a function of $k^2$ alone. The real solid harmonic $S_{lm}(\bm{k})=k^lY_{lm}(\hat{k})$ is a polynomial of degree $l$ in $(k_x,k_y,k_z)$. Note that the actual orbitals we load onto the quantum computer will be the periodic versions of these wavefunctions and since $A_{nl}(k)$ does not depend on $m$, it is only computed once per subshell.

Using the fact that $A_{nl}(k)$ is a function of $k^2$ alone, we can well-approximate it by a finite sum of Gaussians~\cite{Beylkin:2005a}
\begin{equation}
    A_{nl}(k)\simeq\sum_{g=1}^{N_g} c_g e^{-\alpha_g k^2}=\sum_{g=1}^{N_g} c_g \prod_{d\in\{x,y,z\}} e^{-\alpha_g k_d^2}
    \label{eq:exponential_sums}
\end{equation}
with $c_g=\sum_j b_j w_{g,j}$. The parameters $N_g$, $\alpha_g$, and $w_{g,j}$ are provided analytically in Lemma~\ref{lem:exponential_sums} of App.~\ref{app:plane-wave-MPS}. Any admissible truncation $N_g$ must satisfy $N_g\geq z[A_{nl}(k)]+1$ where $z[\cdot]$ counts the number of sign changes on the interval $(0,\sqrt{3}K]$~\cite{Polya:1998a}, and we establish an upper bound on $N_g$ in Theorem~\ref{thm:bond_dimension} of App.~\ref{app:plane-wave-MPS}. The coefficients $b_j$ must be fixed numerically by
\begin{equation}
    \{b_j\}=\arg \min\sum_i \bar{w}_i\left|A_{nl}(k_i)-\sum_{j=l+2}^J \frac{b_j}{(k_i^2+\kappa_{nl}^2)^j}\right|^2
\end{equation}
for a chosen $J$ and bound-level inverse decay length $\kappa_{nl}=\sqrt{2|\varepsilon_{nl}|}$ (for included continuum resonances, $\kappa_{nl}$ must be determined numerically). The weights $\bar{w}_i$ here can be arbitrary as acceptance is determined by the MPS construction, but $\bar{w}_i\propto k_i^{2l+2}\Delta k_i$ are reasonable as they approximate the lattice norm. The second equality in Eq.~\eqref{eq:exponential_sums} illustrates the spatial factorization of the radial wavefunction, demonstrated in Ref.~\cite{Huggins:2025a} for Gaussians in real space and here extended to an orbital with no Gaussian representation in real space. In practice, $N_g$ can often be reduced below the analytic bounds of Lemma~\ref{lem:exponential_sums} by instead fitting $\alpha_g$ and $c_g$ directly via variable projection~\cite{Golub:1973a}. 

We now construct the MPS of the bound-level wavefunctions, which will then be loaded into the quantum computer. To do so, we construct the associated tensor train approximating a single Gaussian in Eq.~\eqref{eq:exponential_sums} (see Lemma~\ref{lem:gaussian}), sum over the $N_g$ terms to obtain $A_{nl}(k)$, and perform an elementwise multiplication with the tensor train constructed for $S_{lm}(\bm{k})$ (see Lemma~\ref{lem:angular}) to obtain the resulting MPS for $\tilde{\phi}_\tau(\bm{k})$. The maximum bond dimension $M$ of this construction, which enters the MPS state-loading algorithm of Ref.~\cite{Huggins:2025a}, is bounded above by Theorem~\ref{thm:bond_dimension}, and we find
\begin{equation}
    M\leq N_g(2q+1)\left\lfloor\frac{(l+2)^2}{4}\right\rfloor\,,
    \label{eq:M_loose}
\end{equation}
with $q$ the degree of the polynomial approximating the one-dimensional Gaussian. Importantly, this bound scales only logarithmically in the number of grid points, and the complexity $\tilde{\mathcal{O}}(n_pM^{3/2})$ of loading the MPS~\cite{Huggins:2025a} only polylogarithmically, rather than linearly as in Refs.~\cite{Pathak:2026a, Rubin:2024a, Babbush:2023a}. Explicitly, to prepare an $\epsilon_\text{MPS}$-close approximation, Theorem~\ref{thm:bond_dimension} establishes
\begin{align}
    N_g&=\frac{1}{\pi^2}\ln\frac{2\Lambda_b}{\epsilon_\text{MPS}}\left[\ln\left(1+\frac{3K^2}{\kappa_{nl}^2}\right)+\frac{1}{l+2}\ln\frac{2\Lambda_b}{\epsilon_\text{MPS}}\right]\cdot[1+o(1)]\,, \\
    q&=8\ln\left(\frac{2^J\Lambda_b}{\epsilon_\text{MPS}}\right)+\mathcal{O}(1)\,,
\end{align}
where $\Lambda_b\geq 1$ measures cancellation between coefficients $b_j$ of differing sign and $J$ is a fixed constant. See App.~\ref{app:plane-wave-MPS} for more details. The grid dependence enters only through $\ln(1+3K^2/\kappa_{nl}^2)\approx (2\ln 2)n_p+\mathcal{O}(1)$, such that the maximum MPS bond dimension per electron is
\begin{equation}
    M=\mathcal{O}\left(\left(n_p+\ln\frac{\Lambda_b}{\epsilon_\text{MPS}}\right)\ln^2\frac{\Lambda_b}{\epsilon_\text{MPS}}\left\lfloor \frac{(l+2)^2}{4}\right\rfloor\right)\,.
    \label{eq:asymptotic_bond_dim}
\end{equation}
Since Eq.~\eqref{eq:M_loose} is a product of three independently bounded factors, it is loose, and instead simply serves to prove the rank is $\mathcal{O}(n_p)$ as it is for Gaussian primitives. In practice, the tensor train will be built from the analytic sum of Gaussians for the classically solved orbitals, then rounded~\cite{Oseledets:2011a}.

While this polylogarithmic complexity holds for the set $\mathcal{P}$ of bound levels, the continuum electron wavefunctions act as spherical waves inside the Wigner-Seitz cell with a sharp truncation at the boundary. In this case, $N_g$ scales as $\Omega(2^{n_p})$ when counting the number of zeroes over the grid length. Our bound on the bond dimension then scales as $\Omega(N^{1/3})$, and the construction loses its polylogarithmic guarantee.

We thus treat the two classes of electrons differently using a hybrid reference state. Electrons in $\mathcal{P}$ are loaded from the MPS construction we have provided while each continuum electron is initialized in a single plane-wave state $\ket{\bm{k}}$, a product state generated from Pauli-$X$ gates alone, and then orthogonalized with respect to states in $\mathcal{P}$. These continuum orbitals are precisely the states of Ref.~\cite{Herring:1940a}, generated by $Q\ket{\bm{k}}$ with $Q=1-\Pi_\mathcal{P}$ the complement of the projector $\Pi_\mathcal{P}$ onto states $\tau\in\mathcal{P}$. The Mermin-Kohn-Sham mean-field reference state of Ref.~\cite{Pathak:2026a} already factorizes, for any such $\mathcal{P}$, into bound and continuum determinants, and our hybrid preparation preserves this structure but replaces the Kohn-Sham continuum orbitals by orthogonalized plane waves. A similar spectral partitioning was introduced classically~\cite{Sadigh:2023a}, which showed that the partitioned free energy is an upper bound on the unpartitioned one and that fewer exact states are needed as temperature increases, a useful feature for hot dense plasmas. The difference is that our continuum electrons occupy plane waves orthogonalized to the bound levels, whereas Ref.~\cite{Sadigh:2023a} represents the high-energy domain by a free-electron gas without imposing orthogonality. Relative to Kohn-Sham continuum orbitals, both choices add to the energy spread of the reference state. We eliminate the error due to this energy spread via wQPE; the remaining error lies in the eigenstate-sampling weights, which are those of the mean-field ensemble and which we do not bound here.

We now turn to the classical Boltzmann sampler that will determine which configurations are actually loaded into the first-quantized electron registers. A configuration $\mathcal{C}=(\mathcal{S},\eta_{f,\sigma},\mathcal{K}_\sigma)$ is fixed by a set of bound spin-orbitals $\mathcal{S}\subseteq \mathcal{P}\times\{\uparrow,\downarrow\}$, the number $\eta_{f,\sigma}$ of continuum electrons of each spin $\sigma$, and a set $\mathcal{K}_\sigma$ of $\eta_{f,\sigma}$ distinct lattice momenta. Each configuration is drawn classically in two steps. First, $\mathcal{S}$ and $\eta_{f,\sigma}$ are chosen according to the mean-field distribution
\begin{equation}
    P_\text{MF}(\mathcal{S},\eta_{f,\uparrow},\eta_{f,\downarrow})=\frac{1}{\mathcal{Z}}\prod_{(\tau,\sigma)\in \mathcal{S}}e^{-\beta\varepsilon_{\tau}}e_{\eta_{f,\uparrow}}^c e_{\eta_{f,\downarrow}}^c\,,
    \label{eq:MF_distribution}
\end{equation}
with $|\mathcal{S}|+\eta_{f,\uparrow}+\eta_{f,\downarrow}=\eta$, and where $\mathcal{Z}$ is the canonical partition function and $e_{\eta_{f,\sigma}}^c$ is the canonical partition function of $\eta_{f,\sigma}$ noninteracting electrons of one spin in the Kohn-Sham continuum. These correspond to the elementary symmetric polynomials of degree $\eta_{f,\sigma}$ in the continuum Boltzmann factors, which can be evaluated recursively via techniques in noninteracting fermion theory~\cite{Barghathi:2020a}. Since $e_{\eta_{f,\sigma}}^c$ is the Kohn-Sham value, this step fixes the partitioning with $\eta_b=|\mathcal{S}|$ bound electrons and $\eta_f=\eta_{f,\uparrow}+\eta_{f,\downarrow}$ continuum electrons. In the second step, each of the $3\eta_{f,\sigma}$ components $j$ of the continuum momenta $\bm{k}=\Delta k(j_x,j_y,j_z)$ is drawn independently from the discrete Gaussian $\text{Pr}(j)\propto e^{-\beta \Delta k^2j^2/2}$, corresponding to the free-electron weights. Samples with repeated momenta are redrawn, but since the continuum is highly nondegenerate, this is rare.

Once we have our full configuration $\mathcal{C}$, the last step is to load it onto the quantum computer. Each of the $\eta$ registers is assigned a flag qubit to determine if it is a bound or continuum state. The flag, level index $\tau$, and drawn momentum $\bm{k}$ are prepared using Pauli-$X$ gates from the classical reference configuration. Then each spin block is antisymmetrized via a sorting subroutine scaling as $\mathcal{O}(\eta n_p\log^2\eta)$~\cite{Berry:2018a}. Next, we apply the reflections of Ref.~\cite{Huggins:2025a},
\begin{equation}
    U_\text{orth}=\prod_{\tau\in\mathcal{P}}(I-2|w_\tau\rangle\langle w_\tau|)\,, \qquad |w_\tau\rangle=\frac{1}{\sqrt{2}}(\ket{1}\ket{\tau}-\ket{0}\ket{\phi_\tau} ) 
    \label{eq:reflections}
\end{equation}
to every register, with $\ket{\phi_\tau}$ the MPS of the orbital indexed by $\tau$, prepared via the quantum circuit of Ref.~\cite{Schon:2005a} and controlled on the flag qubit. When acting on the two classes of electrons, this gives
\begin{equation}
    U_\text{orth}|1,\tau\rangle=|0,\phi_\tau\rangle\,, \qquad U_\text{orth}|0,\bm{k}\rangle=|0,Q\bm{k}\rangle+ \sum_{\tau\in\mathcal{P}}\langle\phi_\tau|\bm{k}\rangle |1,\tau\rangle\,,
    \label{eq:OPW}
\end{equation}
where the bound orbital is loaded as in Ref.~\cite{Huggins:2025a} in the first identity, but the second identity reveals that the same reflection applies $Q$ to every plane wave (with the unwanted quantity stored in the $1$ state of the flag qubit). Since $U_\text{orth}$ is the same for every register, it commutes with the antisymmetrizer, allowing us to perform the antisymmetrization first. This requires each flag qubit to be permuted with its register. Finally, we measure the flag qubits. If all flags are 0, the resulting state is the correct antisymmetrized product of occupied bound orbitals and orthogonalized plane waves for the configuration. This happens with success probability
\begin{equation}
    p_\text{orth}(\mathcal{K})=\prod_\sigma \det\left(I-\xi_\sigma^\dagger \xi_\sigma^{\phantom{\dagger}}\right)\,,\qquad (\xi_\sigma)_{\tau,j}=\langle\phi_\tau|\bm{k}_j\rangle
    \label{eq:MPS_succ_prob}
\end{equation}
which depends only on the sampled momenta, but not on $\mathcal{S}$. If a flag returns 1, we can keep the configuration $(\mathcal{S},\eta_{f,\sigma})$ and redraw only the momenta $\bm{k}$. This is important as redrawing $\mathcal{S}$ and $\eta_{f,\sigma}$ would bias the sampling toward fewer continuum electrons. We note that for our particular applications in Sec.~\ref{sec:Applications}, the success probability is large since the randomly sampled thermal plane waves are already nearly orthogonal to states in $\mathcal{P}$.

The number of Toffoli gates needed to sequentially load an MPS of bond dimension $M$, using $b_\text{rot}$ rotation-angle qubits, is bounded above by~\cite{Huggins:2025a}
\begin{equation}
    C_\text{MPS}=\sum_c \left[32(1+\sqrt{2})\sqrt{b_\text{rot}+1}M_c\sqrt{\bar{M}_c}+(8b_\text{rot}-15)M_c\log(2\bar{M}_c)\right]\,,
    \label{eq:C_MPS_alone}
\end{equation}
where $\bar{M}_c$ denotes the maximum of the adjacent bond dimensions across a cut $c$, rounded up to a power of two. The sum $\sum_{\tau\in\mathcal{P}} C_\text{MPS}^{(\tau)}$ over all electronic bound levels gives the full cost.

Each spin block is then antisymmetrized at a cost of $C_\text{as}$ Toffoli gates. Using Batcher's merge-sort~\cite{Batcher:1968a} on $x$ wires padded to the next power of two requires $N_B(x)=x\log x(\log x-1)/4 + x-1$ comparators, each of which requires $3n_p+16$ Toffoli gates~\cite{Abrams:1997a, Berry:2018a}. Finally, the reflections of Eq.~\eqref{eq:reflections} are implemented on every register, corresponding to a controlled MPS preparation and its inverse, plus a reflection about $|0\rangle$ on the $3n_p+4$ qubits. This costs $C_\text{ref}$ Toffoli gates. In total, the cost of preparing the thermal reference state $|\psi_\mathcal{C}\rangle$ for the configuration $\mathcal{C}$ is
\begin{equation}
    C_{\psi_\mathcal{C}}=C_\text{as}+C_\text{ref}\,,\qquad C_\text{as}=2N_B(\lceil\eta/2\rceil)[3n_p+16]\,, \qquad C_\text{ref}=\eta\sum_{\tau\in\mathcal{P}}\left[2C_\text{MPS}^{(\tau)}+3n_p+5\right] \,.
    \label{eq:C_MPS}
\end{equation}
The probability $p_\text{orth}$ of successfully loading and orthogonalizing this state is given by Eq.~\eqref{eq:MPS_succ_prob} and upon failure, only the momenta must be redrawn, so the expected cost is $C_{\psi_\mathcal{C}}/\bar{p}_\text{orth}$, since each new sample succeeds independently with mean probability $\bar{p}_\text{orth}$. These costs are compiled and evaluated in PennyLane~\cite{Bergholm:2018a}.

\subsubsection{Energy Projection by Windowed Phase Estimation}
\label{subsubsec:wQPE}

In order to perform wQPE, we prepare the index register in a discrete prolate spheroidal sequence (DPSS) window~\cite{Kristjuhan:2026a},
\begin{equation}
    |v\rangle=\sum_{j=0}^{N_w}v_j|j\rangle\,, \qquad v_j=\frac{1}{\lambda_\text{max}}\sum_{k=0}^{N_w}\frac{\sin(2\pi\zeta(j-k))}{\pi(j-k)}v_k\,,
    \label{eq:DPSS_window}
\end{equation}
where $|v\rangle$ is the eigenvector with maximum eigenvalue $\lambda_\text{max}$ and the half-width $\zeta$ fixes the fraction $1-\lambda_\text{max}$ of the window's spectral weight that falls outside the interval $|\varphi|\leq 2\pi\zeta$. This can be well-approximated by an $\ell$-site MPS over the $\ell$ index qubits with bond dimension 4~\cite{Kristjuhan:2026a}.

For qubitized quantum phase estimation~\cite{Babbush:2018a, Low:2019b}, we must implement controlled walk operators $W=RU_{H_\text{el}}$, consisting of a reflection $R=2|0\rangle\langle 0|-I$ and a block encoding of the first-quantized LCU Hamiltonian $H_\text{el}=\sum_kc_k U_k$, given by~\cite{Su:2021a}
\begin{equation}
    U_{H_\text{el}}=(\textsc{prep}^\dagger\otimes I)\textsc{sel}(\textsc{prep}\otimes I)\,, \qquad \textsc{prep}|0\rangle=\sum_k\sqrt{\frac{c_k}{\lambda}}|k\rangle\,,\qquad \textsc{sel}=\sum_k |k\rangle\langle k|\otimes U_k\,,
\end{equation}
with $\lambda=\sum_kc_k$ the one-norm. Instead of always applying forward steps $W^j$ in the walk, as in standard QPE, wQPE follows Refs.~\cite{Babbush:2018a, Lee:2021a} and applies symmetric powers $W^{2j-N_w}=W^j(W^\dagger)^{N_w-j}$ of forward and reverse steps, where $W^\dagger=U_{H_\text{el}}R$ and $j\in[0,N_w]$. In this case, controlling on $W$ or $W^\dagger$ requires only controlling the reflections $R$, not the block encodings $U_{H_\text{el}}$.

Then for a given step $u$ of the walk, we apply $W$ if $u\leq j$ and $W^\dagger$ otherwise. Writing out the product, adjacent reflections cancel at the boundary $j$, such that
\begin{equation}
    W^{2j-N_w}=R^{c_{N_w}}U_{H_\text{el}}\left[\prod_{u=N_w-1}^1 R^{\mathbbm{1}[u\neq j]}U_{H_\text{el}}\right]R^{1-c_1}\,,
    \label{eq:multiplexed_walk}
\end{equation}
with $c_u=\mathbbm{1}[u\leq j]$. Each step of the walk thus requires one block encoding $U_{H_\text{el}}$, a comparator between the $\ell$-qubit register and the classical constant $u$, and a controlled reflection.

Using the DPSS window of Eq.~\eqref{eq:DPSS_window}, the energy is measured with a kernel whose FWHM is $c_D/t_\text{QPE}$, with $t_\text{QPE}=N_w/\lambda$ the effective evolution time and $c_D$ a dimensionless constant of the window. Resolving $\delta\omega$ in $\omega$ requires two independent energy measurements, whose kernels convolve into a kernel of FWHM $c_\text{conv} c_D/t_\text{QPE}$, where $c_\text{conv}$ is a second constant of the window, and thus
\begin{equation}
    N_w=\left\lceil\frac{c_\text{conv}c_D\lambda}{\delta\omega}\right\rceil\,,\qquad \ell=\lceil\log(N_w+1)\rceil\,.
    \label{eq:num_window_terms}
\end{equation}

In order to construct the block encoding $U_{H_\text{el}}$, we use the optimized oracles developed in Ref.~\cite{Su:2021a}. Within our average-atom framework, two simplifications can be made. First, with only one atom centered at the origin, we can ignore the cost of preparing the superposition over nuclei, unary iterating over the nuclei, and computing their structure factors. However, the dominant cost of performing the controlled-\textsc{swap} gates on the electron registers persists (see Table II of Ref.~\cite{Su:2021a}). Second, the average-atom model is spherically symmetric, so the dipole response along one axis suffices. This symmetry is only possible when the plasma microfield can be neglected, and after the ensemble average. A single configuration is not spherically symmetric, but the Boltzmann sampling weights all magnetic levels and all orientations of momenta equally, so the averaged response is isotropic. Averaging one spatial axis over all configurations thus gives the full dipole response.

\begin{figure*}
    \centering
    \begin{minipage}[b]{0.3\textwidth}
        \centering
        \includegraphics[height=1.7in]{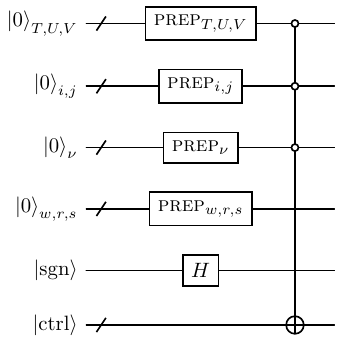} \\
        (a) \textsc{prep}
    \end{minipage}%
    ~ 
    \begin{minipage}[b]{0.7\textwidth}
        \centering
        \includegraphics[height=1.7in]{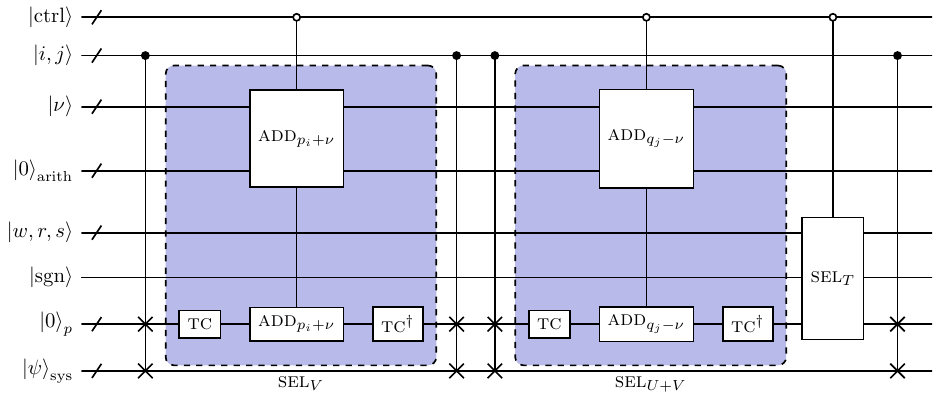} \\
        (b) \textsc{sel}
    \end{minipage}
\caption{The LCU oracles for the average-atom model. (a) The \textsc{prep} oracle in terms of the optimized subroutines of Ref.~\cite{Su:2021a}. Superpositions are prepared over the Hamiltonian terms $\{T,U,V\}$, the electron indices $\{i,j\}$, and the momentum transfer $\nu$. The $\ket{w,r,s}$ state is prepared for block encoding $T$. A qubit $|\text{sgn}\rangle$ is initialized to store the sign of the momentum and three control qubits are set via a Toffoli network to control the branching in \textsc{sel}. (b) The \textsc{sel} oracle in terms of the optimized subroutines of Ref.~\cite{Su:2021a}. Individual electron momenta are swapped into a working register and arithmetic is performed there via Eq.~\eqref{eq:arithmetic}. The \textsc{tc} gates of Eq.~\eqref{eq:twos_complement} then convert the signed integer into a two's complement to simplify the addition. Note that the controlled-\textsc{swap} gates of the first branch are controlled on $|i\rangle$, while those of the second branch are controlled on $|j\rangle$.}
    \label{fig:LCU_oracles}
\end{figure*}

We start by preparing the initial superposition, which can be constructed from a series of \textsc{prep} oracles in Ref.~\cite{Su:2021a}. The oracle $\textsc{prep}_{T,U,V}$ rotates between the $T$ and $U+V$ branch selection subspaces. For the applications we consider in Sec.~\ref{sec:Applications}, we use the branch structure corresponding to the case $\lambda_T>3(\lambda_U+\lambda_V)$ which selects the $T$ branch on failure of $U+V$ preparation. Additionally, since we have a charge-neutral simulation cell, the Toffoli cost is slightly reduced~\cite{Su:2021a}.
The oracle $\textsc{prep}_{i,j}$ generates a superposition over the $\eta$ electron indices and the oracle $\textsc{prep}_\nu$ prepares a superposition over the momentum transfer states $\sum_{\nu\neq 0} \|\nu\|^{-1}\ket{\nu}$. Lastly, the oracle $\textsc{prep}_{w,r,s}$ prepares the particular $|w,r,s\rangle$ states that are needed in $\textsc{sel}_T$ to block encode the kinetic operator. See Fig.~\ref{fig:LCU_oracles} for an explicit construction.

Similarly, the \textsc{sel} oracle can be constructed from a series of subroutines provided and optimized in Ref.~\cite{Su:2021a}. First, rather than performing 
controlled arithmetic on every electron, we swap an individual electron's momentum into a working register and perform arithmetic there, which is more efficient. We then apply the oracles $\textsc{sel}_T$, $\textsc{sel}_{V}$, or $\textsc{sel}_{U+V}$ depending on the state of the $|\text{ctrl}\rangle$ qubit. In the interaction branches where arithmetic is required, the signed integer momenta states $|s,x\rangle$ are mapped to a two's complement encoding via
\begin{equation}
    \textsc{tc}|s,x\rangle=|(1-s)x+s(2^{n_p}-x)\rangle\,,
    \label{eq:twos_complement}
\end{equation}
to simplify the reversible arithmetic subroutines
\begin{equation}
    \textsc{add}|x\rangle|y\rangle=|x\rangle|x+y\rangle\,, \qquad \textsc{mul}|x\rangle |y\rangle|z\rangle = |x\rangle |y\rangle |z\oplus xy\rangle\,.
    \label{eq:arithmetic}
\end{equation} 
The kinetic term simply applies a Pauli-$Z$ phase to the sign qubit $|\text{sgn}\rangle$ controlled on the product $p_{w,r}p_{w,s}$ used to realize the kinetic energy $\|k_p\|^2$. See Fig.~\ref{fig:LCU_oracles} for an explicit construction.

The full block encoding cost, $C_\text{BE}$, of this prescription can be compiled from the analytic expressions in Ref.~\cite{Su:2021a}.
Each wQPE implementation applies the walk operator $N_w$ times. This cost scales with the one-norm of the Hamiltonian $\lambda=\lambda_T+\lambda_U+\lambda_V$, where for a neutral simulation cell $Z=\eta$, and the momentum transfer one-norms can be evaluated directly on the grid, such that Eq.~\eqref{eq:one-norms_general} becomes
\begin{equation}
    \lambda_T=\frac{3\pi^2\eta}{2\Delta^2}\,,\qquad \lambda_U=\frac{\eta^2 C_\nu}{2\pi \Delta}\,,\qquad \lambda_V=\frac{\eta(\eta-1)C_\nu}{4\pi\Delta}\,,
    \label{eq:one-norms}
\end{equation}
where $C_\nu$ is a geometrical constant of the cubic grid, derived from the Riemann sum $\lambda_\nu=\sum_{\nu\neq 0}\|\nu\|^{-2}\to C_\nu2^{n_p-1}+\mathcal{O}(1)$. Thus, at fixed grid spacing, shrinking the cell removes qubits only logarithmically and has no impact on the query complexity. The run time is fully determined by the grid spacing, which is set by the accuracy required for the absorbing level. 

Applying the first-quantized qubitization algorithm from Ref.~\cite{Su:2021a} for a single nucleus of charge $Z$, the one-norm is
\begin{equation}
    \lambda=\frac{1}{p_\text{eq}}\left[\frac{3\pi^2\eta}{2\Delta^2}+\frac{\eta Z\lambda_\nu}{\pi L}+\frac{\eta(\eta-1)\lambda_\nu}{2\pi L}\right]
    \label{eq:one-norm}
\end{equation}
with $p_\text{eq}$ the success probability of preparing the equal superposition and $\lambda_\nu$ summed exactly over the lattice.

The Toffoli cost for a single step of the walk operator $W=RU_{H_\text{el}}$ is provided in Theorem 4 of Ref.~\cite{Su:2021a}. For the case of a single nucleus located at the origin, the cost simplifies as
\begin{equation}
\begin{aligned}
    C_\text{BE}&=\underbrace{2b_T+14n_\eta +8b_r+6}_{\text{superpositions over }T,U,V;\: i,j}+\underbrace{3n_p^2+15n_p+4b_M(n_p+1)-7}_{1/|\nu|\text{ state}}+\underbrace{2(2n_p+2b_r-7)}_{w,r,s\text{ state}} \\
    &\qquad\qquad+\underbrace{12\eta n_p}_{\textsc{cswap}}+\underbrace{5(n_p-1)+2}_{\textsc{sel}_T}+\underbrace{24n_p}_{\pm \nu}+\underbrace{2n_\eta +6n_p+b_M+18}_{\text{reflection }R}
    \label{eq:C_BE}
\end{aligned}
\end{equation}
where $b_T$ is the number of qubits to select between the $T$ and $U+V$ branch, $n_\eta=\lceil\log\eta\rceil$, $b_r=7$ is the number of qubits storing the rotation in the equal superposition, and $b_M$ is the number of bits of precision in the $|\nu|^{-1}$ state preparation. The choice in $b_T$ and $b_M$ is set by the discretization errors of Theorem 4 in Ref.~\cite{Su:2021a}, such that their combined contributions are at most 10\% of the resolution $\delta\omega$.

With the qubitized walk operator, we can then employ wQPE using the DPSS window of Eq.~\eqref{eq:DPSS_window}. The $\ell$-qubit index state is prepared from an $\ell$-site MPS of bond dimension 4 via the quantum circuit of Ref.~\cite{Kristjuhan:2026a}, using $17(\ell-4)+24$ single qubit rotations, synthesized to precision $10^{-10}$ with $0.53\log(1/\epsilon)+4.86$ $T$ gates on average~\cite{Kliuchnikov:2023a} for a total of $C_\text{win}$ $T$ gates, which we convert at four $T$ gates per Toffoli. The walk operator is multiplexed per Eq.~\eqref{eq:multiplexed_walk}. The DPSS window is parameterized by $\zeta=\text{TBP}/(N_w+1)$ and we choose the time-bandwidth product $\text{TBP}$ such that the out-of-band energy is $1-\lambda_\text{max}$. This fixes the window kernel FWHM which sets $N_w$ and $\ell$ through Eq.~\eqref{eq:num_window_terms}. Combining these costs, we find that
\begin{equation}
    C_\text{wQPE}=N_w(C_\text{BE}+\ell-1)+\frac{C_\text{win}}{4}+\frac{\ell(\ell-1)}{2}\,.
    \label{eq:C_QPE}
\end{equation}

The total number of logical qubits is calculated from the size of the system register and the number of ancilla qubits needed to implement the qubitized walk operator which is dominant. All other steps in the algorithm can reuse the ancillas needed for $W$. Using the qubit costs of Ref.~\cite{Su:2021a}, simplified to the case of a single nucleus at the origin, the total number of qubits is
\begin{equation}
        Q=\underbrace{3\eta n_p}_{\text{System}}+\underbrace{3n_p^2+17n_p+b_M(4n_p+5)+b_T+2n_\eta+2\ell+36}_{\text{Ancillas}}\,.
        \label{eq:logical_qubits}
\end{equation}

The dominant ancilla cost is from computing $|\nu|^2$ and multiplying it during state preparation, included to avoid additional gate overheads from uncomputation with Toffoli gates. If one instead wishes to reduce the number of ancilla qubits, the arithmetic can be computed directly with measurement-uncomputed adders. This qubit-reduced variant instead gives
\begin{equation}
    Q_\text{qr}=Q-\left[3n_p^2+(4b_M-5)n_p+2 b_M-5\right]\,,\qquad C_\text{BE,qr}=C_\text{BE}+\left[3n_p^2+(4b_M+1)n_p+4b_M+1\right]\,.
\end{equation}

\subsection{Dipole Perturbation}
\label{subsec:dipole_state}
Once we have the thermal state projected into a window near an eigenstate $|n\rangle$ of $H_\text{el}$ for the particular configuration, we then prepare the dipole state $|\chi\rangle=\hat{O}|n\rangle/\|\hat{O}|n\rangle\|$ using the dipole operator $\hat{O}\in\{\hat{X},\hat{P}\}$. As motivated in Sec.~\ref{sec:opacity}, we can either implement $\hat{X}=\sum_k\hat{x}_k$ in the length gauge or $\hat{P}=\sum_k\hat{p}_k$ in the velocity gauge. For either gauge, we present a new \emph{stencil block encoding} that also applies more generally to any Hermitian operator whose evolution can be implemented efficiently, such as fast-forwardable operators~\cite{Gu:2021a}. 

Let $\hat{O}$ be a Hermitian operator with a corresponding unitary $e^{i\alpha \hat{O}}$ that is efficient to implement for a kick strength $\alpha>0$. Given controlled access to $e^{\pm i\alpha\hat{O}}$, the quantum eigenvalue transformation of unitary matrices~\cite{Dong:2022a} could produce a polynomial approximation to $\hat{O}$ itself, but it requires phase-angle optimization, as is typical of QSVT~\cite{Gilyen:2019a}. Instead, we use a linear combination of unitaries (LCU) of the phase kicks whose closed-form coefficients follow from the central finite-difference stencil for a first derivative~\cite{Fornberg:1988a, Kharazi:2025b}. This yields a trigonometric polynomial in $\hat{O}$ that is flat about $\hat{O}=0$. In Ref.~\cite{Kharazi:2025b}, the central-difference stencil was used to discretize a first derivative on a grid. Here we use the same construction to linearize $\sin(\alpha \hat{O})$.

First, define the function
\begin{equation}
    f_s(\theta):=\sum_{j=1}^s a_j\sin(j\theta)
    \label{eq:LCU-stencil}
\end{equation}
with coefficients $a_j$ chosen such that $f_s(\theta)=\theta+\mathcal{O}(\theta^{2s+1})$. Substituting the Taylor series expansion of $\sin(x)$ into $f_s(\theta)$, subject to these coefficient constraints, defines a Vandermonde-like system~\cite{Gautschi:1983a}. The unique solution is
\begin{equation}
    a_j=(-1)^{j-1}\frac{2(s!)^2}{j(s-j)!(s+j)!}\,,
    \label{eq:stencial_coeffs}
\end{equation}
corresponding to twice the $2s$th order central-difference stencil for a first derivative.

In its operator form, we then have
\begin{equation}
    \frac{1}{\alpha}f_s(\alpha\hat{O})=\hat{O}-c_s \alpha^{2s}\hat{O}^{2s+1}+\mathcal{O}(\alpha^{2s+2})\,,\qquad c_s=\frac{1}{(2s+1)\binom{2s}{s}}
\end{equation}
and the LCU one-norm is
\begin{equation}
    \sum_{j=1}^s |a_j|=H_s
    \label{eq:stencil_norm}
\end{equation}
where $H_s=\ln s+\gamma_E+\mathcal{O}(1/s)$ is the $s$th harmonic number, and $\gamma_E$ the Euler constant.

The relative truncation error on the spectrum is
\begin{equation}
    \epsilon_\text{dip} = \max_{|\theta|\leq \alpha O_\text{max}}\left|\frac{f_s(\theta)}{\theta}-1\right|\approx c_s(\alpha O_\text{max})^{2s}
    \label{eq:relative_truncation_error}
\end{equation}
with $O_\text{max}$ corresponding to the grid maximum. Since $H_s$ grows only logarithmically in $s$ while $c_s$ decreases geometrically, the amplification overhead relative to an ideal block encoding decreases rapidly with $s$ and then saturates. Letting $\theta_s(\epsilon_\text{dip})$ be the largest $\alpha O_\text{max}$ for a given $\epsilon_\text{dip}$, the success probability is
\begin{equation}
    p_\text{dip}=\frac{\langle n|\hat{O}^2|n\rangle}{\|\hat{O}\|^2}\left(\frac{\theta_s(\epsilon_\text{dip})}{H_s}\right)^2\,.
    \label{eq:stencil_LCU_success}
\end{equation}
Eqs.~\eqref{eq:relative_truncation_error} and~\eqref{eq:stencil_LCU_success} are worst case bounds that assume every electron may reach the grid maximum. In practice, the bias is set by the distribution of $\hat{O}$ on the actual state, allowing for a stronger kick. This can be estimated from the converged average-atom density as in Eqs.~\eqref{eq:expectation_kick}--\eqref{eq:dipole_prob_estimate}.
While alternative encoding formulations, such as using QROM to load $\arcsin(x)$ or Newton's method, are exact in principle, they will require on-the-fly arithmetic for every electron, which incurs a larger computational overhead at small $s$ than phase additions.

It is important to distinguish the LCU, which prepares the stencil coefficients and creates a superposition of the $2s$ phase kicks, from the implementation of each kick $e^{\pm ij\alpha\hat{O}}$. The LCU still block encodes $f_s(\alpha\hat{O})/H_s$ with success probability $p_\text{dip}$, but requires neither QSVT phase angles nor Hamiltonian simulation. Since both dipole operators are diagonal in their respective bases, each kick is a phase. Controlled on the LCU index state, the phase is added to a phase-gradient state~\cite{Gidney:2018a, Sanders:2020a} via binary addition. In the velocity gauge, the phase is computed from the sum of the momentum registers, but if the dipole operator requires a more complex spatial dependence (length gauge), the implementation requires binary arithmetic and a QROM to compute the phase before phase-gradient addition.

\subsubsection{Length Gauge}

In the length gauge, the total position operator $\hat{X}$ is not periodic, and thus has a discontinuity on a torus, with matrix elements that depend on where the boundary is placed. Standard techniques for handling this include the many-body Berry-phase approach of Ref.~\cite{Resta:1998a} or the application of a spatial window function to suppress amplitudes at the boundary. We will employ a radial window, which defines a new position operator 
\begin{equation}
    \tilde{X}=\sum_{k=1}^{\eta} w(r_k)x_k\,,\qquad w(r_k)=\frac{1}{2}\text{erfc}\left(\frac{r_k-r_c}{d}\right)
    \label{eq:position_windowed}
\end{equation}
with $r_k=|\bm{r}_k|$ the distance of electron $k$ from the nucleus, $r_c$ the cutoff on the radius, and $d$ the width of the transition. The parameters $r_c$ and $d$ can be chosen from a scan over $(r_c,d)$ on the one-body average-atom transitions of Sec.~\ref{sec:Applications}. For each pair, the in-band spectrum of $w(r)x$, broadened to the target resolution, can be evaluated and the pair yielding the smallest grid maximum $\tilde{X}_\text{max}$ would be chosen. This window leaves $x$ unchanged for $r\lesssim r_c-2d$, where bound orbitals carrying in-band transitions are concentrated, and suppresses $x$ beyond $r_c$. This ensures $w(r)x$ is continuous and periodic on the torus, provided $w(r)$ vanishes at the cube faces $r_c+3d\lesssim L/2$. The window reproduces the physical dipole only for transitions whose density $\phi_f^*\phi_n$ is localized within $r_c$. This condition holds for transitions out of bound orbitals, which carry the in-band dipole strength here, but fails for free-free absorption at low frequency, where both states are delocalized.

We can block encode $\tilde{X}$ using the LCU framework described above. First, the $\lceil \log s\rceil+1$ index qubits are prepared in a superposition weighted by the stencil coefficients:
\begin{equation}
    \textsc{prep}_{a}|0\rangle^{\otimes \lceil\log s\rceil+1}=\sum_{j=1}^{s}\sum_{\pm} \sqrt{\frac{|a_j|}{2H_s}}|j\rangle|\pm\rangle\,.
    \label{eq:prep_X}
\end{equation}
To make $\tilde{X}$ diagonal, we apply a quantum Fourier transform to each of the $3\eta$ one-dimensional momentum registers. We then compute $r^2$ onto a $2n_p$-qubit register of the workspace for each electron using reversible binary arithmetic quantum circuits. This incurs a cost of $3n_p^2-n_p-1$ Toffoli gates~\cite{Su:2021a}. A QROM storing $N_\text{tab}$ unique entries is then indexed on $r^2$ and loads $b_\text{grad}$-bit coefficients $(c_0,c_1)$ corresponding to a linear interpolation of the window $w\approx c_0+c_1\delta$. This requires $N_\text{tab}-1$ Toffoli gates from unary iteration~\cite{Babbush:2018a}, and the offset $\delta$ carries the $n_\delta=2n_p-10$ least significant bits of $r^2$. Combining these, the cost of computing the windowed dipole perturbation $\tilde{X}$ is
\begin{equation}
     c_x=3n_p^2-n_p+(N_\text{tab}-1)+(2b_\text{grad}n_{\delta}-b_\text{grad})+(b_\text{grad}-1)+(2b_\text{grad}n_p-b_\text{grad})\,.
\end{equation}
Including the cost of adding $\pm j\alpha w(r)x$ to a phase-gradient register controlled on the $n_s=\lceil \log s\rceil$ index qubits~\cite{Gidney:2018a, Sanders:2020a}, the $6\eta$ one-dimensional Fourier transforms, and the coherent alias-sampling implementation of $\textsc{prep}_a$~\cite{Babbush:2018a}, the full dipole block encoding cost is
\begin{equation}
    C_\text{dip}^X=\eta(2c_x+(n_s+1) b_\text{grad})+6\eta\frac{n_p(n_p-1)}{2}+2(s+n_s+b_\text{grad}-1)\,.
    \label{eq:C_LCU}
\end{equation}

\begin{figure*}
    \includegraphics[width=\textwidth]{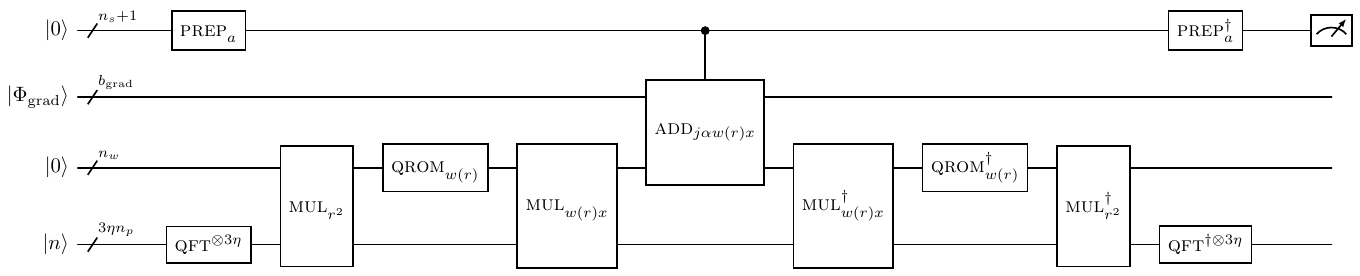}
    \caption{Block encoding of $f_s(\alpha\tilde{X})/H_s$, the windowed length-gauge dipole. $\textsc{prep}_a$ prepares the superposition of stencil coefficients in Eq.~\eqref{eq:prep_X} on the sign qubit and $n_s=\lceil\log s\rceil$-qubit index register. A quantum Fourier transform is applied to each of the $3\eta$ one-dimensional registers to make $\tilde{X}$ diagonal. For each electron we then compute the dipole phase using the reversible arithmetic subroutines of Eq.~\eqref{eq:arithmetic}. First, $r^2$ is computed into a $2n_p$-qubit workspace register, and \textsc{qrom} loads the two coefficients generating a linear interpolation of the window $w(r)$ from the most significant bits of $r^2$ on a $2b_\text{grad}$-qubit workspace. Then the product $w(r)x$ is computed on a $b_\text{grad}$-qubit workspace. Controlled on the index register, the phase $j\alpha w(r)x$ is added to a phase-gradient state $|\Phi_\text{grad}\rangle$ (with $\alpha$ absorbed into the QROM data) before the index and workspace qubits are uncomputed and the inverse quantum Fourier transform returns to the momentum basis. The workspace requires $n_w=2n_p+3b_\text{grad}$ ancilla qubits split over three registers. Measuring the index register in $|0\rangle$ applies $f_s(\alpha\tilde{X})/H_s$ with success probability $p_\text{dip}$ of Eq.~\eqref{eq:stencil_LCU_success}.}
    \label{fig:LCU_X}
\end{figure*}

Rather than bounding the truncation error via Eq.~\eqref{eq:relative_truncation_error}, which is a worst-case bound, we instead consider the distribution of $\tilde{X}$ on the projected thermal reference state. Expanding $\sin(j\alpha\sum_k w_k x_k)$ to first order in the active electron $k$, we have $\langle f|\exp(it\tilde{X})|n\rangle\approx it\tilde{X}_{fn}\prod_{j\neq k}\langle\exp(itw(r_j)x_j)\rangle_j$, where the expectation value is over the density $\rho_j$ of electron $j$. Assuming (i) the electrons are independent, such that the expectation factorizes, (ii) $\rho_j$ is spherically symmetric, (iii) the active electron's own factor is included in the product, and (iv) the configuration-averaged density is $n_e=\sum_j \rho_j$, then
\begin{equation}
    \langle e^{itw(r)x}\rangle_j=\int d^3r\: \rho_j(r)\text{sinc}(tw(r)r)=1+y_j\,, \qquad y_j=\int d^3 r\:\rho_j(r)[\text{sinc}(tw(r)r)-1]\,.
    \label{eq:expectation_kick}
\end{equation}
It follows that
\begin{equation}
    \prod_j(1+y_j)=\exp \left[\textstyle\sum_j y_j+\mathcal{O}\left(\textstyle\sum_j y_j^2\right)\right]\approx\exp\int d^3 r\:n_e(r)[\text{sinc}(tw(r)r)-1]\equiv \mathcal{D}_X(t)\,,
    \label{eq:D_X(t)}
\end{equation}
and $\mathcal{D}_X(t)=\langle \cos\tilde{X}t\rangle$ such that the matrix element of $\sin(\tilde{X}t)$ is $t\tilde{X}_{fn}\mathcal{D}_X(t)$. Summing the stencil, the in-band amplitude is $\alpha\tilde{X}_{fn}\sum_j a_j j\mathcal{D}_X(j\alpha)$. Since $\mathcal{D}_X(t)$ is even in $t$, and the stencil coefficients satisfy $\sum_j a_j j=1$ and $\sum_j a_j j^{2m+1}=0$ for $1\leq m\leq s-1$, the relative bias of the in-band strength is
\begin{equation}
    B_\text{spec}=\left(\sum_j a_j j\:\mathcal{D}_X(j\alpha)\right)^2-1=\mathcal{O}(\alpha^{2s})
    \label{eq:spec_bias}
\end{equation}
and we require $\max(|B_\text{spec}|, |B_\text{tot}|)\leq \epsilon_\text{bias}$ where $B_\text{tot}=\langle f_s^2\rangle/(\alpha^2\langle\tilde{X}^2\rangle)-1$ is the bias of the total kick strength. This fixes the success probability of applying the dipole perturbation in Eq.~\eqref{eq:stencil_LCU_success} to be
\begin{equation}
    p_\text{dip}=\frac{\langle f_s^2\rangle}{H_s^2}\frac{\|\tilde{X}|n\rangle\|^2}{\langle\tilde{X}^2\rangle}\,
    \label{eq:dipole_prob_estimate}
\end{equation}
and recovers the second equality of Eq.~\eqref{eq:prob_per_bin} for the success probability of counting a measurement in a bin. Since $C_\text{dip}^X$ is negligible in comparison to $C_\text{wQPE}$, the stencil order $s$ enters only through $N_\text{s}$ and $\epsilon_\text{bias}$, and it is chosen by minimizing $C_\text{tot}$ numerically.

\subsubsection{Velocity Gauge}
\label{subsubsec:velocity_gauge}

The total momentum $\hat{P}=\sum_k \hat{p}_k$, on the other hand, is diagonal in the first-quantized momentum basis and inherently periodic on the torus. The velocity gauge therefore requires no window, Fourier transform, or QROM, and additionally retains the free-free absorption lost when windowing the dipole operator. Furthermore, since we are considering an all-electron simulation, every potential in $H_\text{el}$ is local such that $\hat{P}=-i[\hat{X},H_\text{el}]$ without additional commutator terms to preserve gauge equivalence. If we pseudize the $1s$ core, say with nonlocal pseudopotentials $V_\text{nl}$~\cite{Kleinman:1982a}, then $-i[\hat{X},H_\text{el}]=\hat{P}+i[V_\text{nl},\hat{X}]$ which adds a one-body term to be block encoded~\cite{Shokrian:2023a, Berry:2024a}.

\begin{figure*}
    \includegraphics[width=0.8\textwidth]{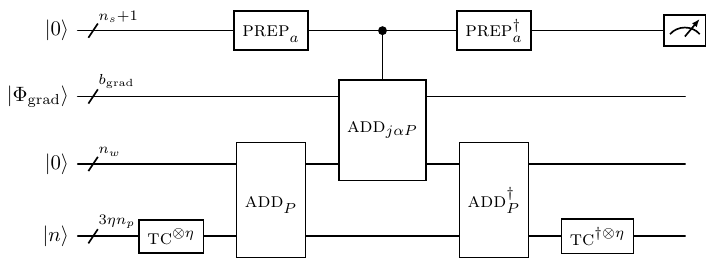}
    \caption{Block encoding of $f_s(\alpha\hat{P})/H_s$, the velocity-gauge dipole with $\hat{P}=\sum_k \hat{p}_k$. $\textsc{prep}_a$ prepares the superposition of stencil coefficients in Eq.~\eqref{eq:prep_X} on the sign qubit and $n_s=\lceil \log s\rceil$-qubit index register. For each electron along one axis, $\textsc{tc}$ maps $p_k$ to two's complement form via Eq.~\eqref{eq:twos_complement} and the total momentum $P$ is accumulated into an $n_w=(n_p+n_\eta)$-qubit workspace. Controlled on the index register, the phase $j\alpha P$ is added to the phase-gradient state $|\Phi_\text{grad}\rangle$ (with $\alpha$ added as a classical constant), before the index and workspace qubits are uncomputed. Measuring the index register in $|0\rangle$ applies $f_s(\alpha \hat{P})/H_s$ with success probability $p_\text{dip}$ of Eq.~\eqref{eq:stencil_LCU_success}.}
    \label{fig:LCU_P}
\end{figure*}

In order to block encode $\hat{P}$, the stencil coefficients are prepared with $\textsc{prep}_a$ of Eq.~\eqref{eq:prep_X} in exactly the same way. Before the kicks, we convert each per-axis momentum to two's complement form via Eq.~\eqref{eq:twos_complement} and sum the component for each electron into an $(n_p+n_\eta)$-qubit workspace $n_w$. For each of the $\lceil\log s\rceil+1$ index qubits and each bit of the sum, a classical constant is added to the phase-gradient register, as shown in Fig.~\ref{fig:LCU_P}.

The full block encoding cost in the velocity gauge is thus
\begin{equation}
    C_\text{dip}^P=2\eta(2n_p+n_\eta)+(n_s+1)(n_p+n_\eta)(b_\text{grad}+1)+2(s+n_s+b_\text{grad}-1)\,,
    \label{eq:C_LCU_P}
\end{equation}
which asymptotically scales only as $\mathcal{O}(\eta n_p+n_s n_p b_\text{grad})$ and unlike Eq.~\eqref{eq:C_LCU}, contains no Fourier transforms, integer squaring, or table lookups.

The worst-case bound on the success probability of Eq.~\eqref{eq:stencil_LCU_success} would use the grid maximum $P_\text{max}=\eta\pi/\Delta$, which grows with the momentum cutoff $K$, but as with the length gauge, we can instead use the distribution of $\hat{P}$ on the state to fix the success probability. Repeating the derivation in Eqs.~\eqref{eq:expectation_kick}--\eqref{eq:D_X(t)} with electron momentum density $n(\bm{k})$ in place of the electron density $n_e$ gives
\begin{equation}
    \mathcal{D}_P(t)=\exp\int d^3 k\: n(\bm{k})[\text{sinc}(tk)-1]=\langle\cos \hat{P}t\rangle
\end{equation}
and Eqs.~\eqref{eq:spec_bias}--\eqref{eq:dipole_prob_estimate} hold with $\tilde{X}$ replaced by $\hat{P}$. In this case $\langle P^2\rangle=2\langle T\rangle/3$ for independent electrons in terms of the kinetic energy $\langle T\rangle$. Once $n(\bm{k})$ is resolved on the grid, neither $\mathcal{D}_P(t)$ nor $p_\text{dip}$ depends on $n_p$, and instead the two gauges differ mainly in the probability of a count in a bin. For a bin at $\omega_b$, Eqs.~\eqref{eq:P_to_X} and~\eqref{eq:prob_per_bin} give
\begin{equation}
    \frac{p_b^P}{p_b^X}=\frac{\alpha_P^2(1+B_\text{spec}^P)}{\alpha_X^2(1+B_\text{spec}^X)}\omega_b^2\,,
    \label{eq:dipole_ratio}
\end{equation}
with $\alpha_O$ the bias-limited kicks of the two gauges. Since $\alpha_O^2\sim 1/\langle\hat{O}^2\rangle$, the velocity gauge is favored whenever $\omega_b\gtrsim(\langle \hat{P}^2\rangle/\langle\tilde{X}^2\rangle)^{1/2}$.

\subsection{Transition-Energy Sampling}
\label{subsec:observable_estimation}
With the dipole state $|\chi\rangle$, we measure its energy by a second application of wQPE with the same window and walk operator as in Sec.~\ref{subsubsec:wQPE}. The classically-computed mean energy $E_\mathcal{C}$ of the configuration resolves the sign ambiguity in the qubitized phase, and is determined from the converged average-atom solution.

Before performing the final energy measurement in the second wQPE, the block-encoding (BE) ancilla register used during the initial state projection, left in an eigenstate of $W$, must be reset to $\ket{0}_{\text{BE}}$. To do this, we can measure a flag marking $|0\rangle_\text{BE}$, and upon failure, apply $U_{H_\text{el}}$ at a cost $C_\text{BE}$, negligible in comparison to $C_\text{wQPE}$. The cost of the second wQPE is then identical to the first wQPE implementation described in Sec.~\ref{subsubsec:wQPE}, up to the overhead of resetting the ancillas. The second wQPE measures the final energy $E_f$ of the dipole-perturbed state $|\chi\rangle$. The remainder of the sampling process is handled via classical post-processing. The transition frequency $\omega = E_f - E_n$ is calculated and tallied as a single count within its corresponding spectral bin $b$ to construct the frequency histogram.

We note that the first application of wQPE projects onto eigenstates within the width of the kernel of $E_n$, rather than a single eigenstate. Thus, cross terms between these near-degenerate initial states survive in a single configuration but only couple states within the FWHM of the DPSS window, $c_D/t_\text{QPE}<\delta\omega/c_\text{conv}$, so the shifted spectral weight still lies within the same bin. Since the measurement $E_n$ itself is used, the resulting histogram remains consistent with Eq.~\eqref{eq:prob_per_bin}. Also, each final measurement carries the window kernel of Eq.~\eqref{eq:DPSS_window} twice, which broadens the measured response. This is accounted for by the factor of $c_\text{conv}$ in Eq.~\eqref{eq:num_window_terms}.

Once the full histogram has been recorded, the opacity follows solely from classical post-processing. Let $n_b$ be the number of measurements in bin $b$ after $N_s$ shots. Each shot falls within a bin $b$ with probability $p_b$ according to Eq.~\eqref{eq:prob_per_bin}, so $1/p_b$ is the expected number of shots per count in bin $b$. After $N_s$ independent shots, the count $n_b$ follows a binomial distribution with mean $N_s p_b$. Since $N_s$ is large and $p_b$ is small, $n_b$ is approximately Poisson distributed, with $\mathbb{V}[n_b]\approx \mathbb{E}[n_b]\approx n_b$. Inverting Eq.~\eqref{eq:prob_per_bin} with $p_b\approx n_b/N_s$, our estimator of the dipole strength over bin $b$ is
\begin{equation}
    S_b=\frac{H_s^2}{\alpha^2(1+B_\text{spec})}\frac{n_b}{N_s}\,.
    \label{eq:bin_strength}
\end{equation}
In the velocity gauge, Eq.~\eqref{eq:bin_strength} estimates $S_b^P$, such that $S^X(\omega_b)=S_b^P/(\omega_b^2\delta\omega)$ by Eq.~\eqref{eq:P_to_X}.
The bias correction $B_\text{spec}$ is computed classically from the thermal reference state, which we solve for in Sec.~\ref{sec:Applications}. Propagating the Poisson error gives $\delta S_b=S_b/\sqrt{n_b}$, where $\delta S_b$ is the standard deviation of the estimator $S_b$. Requiring $n_b=1/\epsilon_\text{stat}^2$ counts in a bin fixes $N_s=1/(p_b\epsilon_\text{stat}^2)$ in Eq.~\eqref{eq:Total_cost}. The dipole strength is computed at the center of the bin $S(\omega_b)=S_b/\delta\omega$, and from this we compute the cross section and then opacity via Eqs.~\eqref{eq:cross-section} and~\eqref{eq:opacity}.

\section{Resource Estimates for Calculating Radiative Opacities}
\label{sec:Applications}

We now apply the algorithm of Sec.~\ref{sec:quantum_algorithm} to two open problems in modeling the solar opacity spectrum: the iron opacity at the highest temperature and density measured in the Z experiments~\cite{Bailey:2015a, Nagayama:2019a}, which approach the conditions at the base of the solar convection zone, and the oxygen lines measured at the Z facility~\cite{Bailey:2025a}. In addition to the analytic Toffoli and logical qubit counts provided in Sec.~\ref{sec:quantum_algorithm}, we perform resource estimation using PennyLane's \texttt{pennylane.estimator} module~\cite{Bergholm:2018a} and report resource requirements for each application. Most of the relevant computational inputs are fixed by the physical parameters of the hot dense plasma. Remaining computational inputs are established from the converged output of the classical average-atom simulation using the \texttt{atoMEC} software~\cite{Callow:2022a, Callow:2022b}, or derived directly from other parameters. The relevant quantities are summarized in Table~\ref{tab:physical_parameters}.

\subsection{Computational Parameters}

We begin by establishing the set of relevant computational parameters that determine the resulting resource estimates, and whose derivations will be common to both applications.

\begin{table}
    \footnotesize
\setlength{\tabcolsep}{16pt}
\renewcommand{\arraystretch}{1.1}
\begin{tabular}{l c c c}
    \toprule
    \textbf{Quantity} & \textbf{Symbol} & \textbf{Iron} & \textbf{Oxygen} \\
    \midrule
    \textbf{\textit{Input Parameters}} & & & \\
    Nuclear charge, electrons per ion & $Z=\eta$ & 26 & 8 \\
    Temperature & $k_BT$ & 195 eV & 148 eV \\
    Mass density & $\rho$ & 0.143 g/cm$^{3}$ & 0.029 g/cm$^{3}$ \\
    Total electron density & $\rho_e$ & $4.00\times 10^{22}$ cm$^{-3}$ & $8.60\times 10^{21}$ cm$^{-3}$ \\
    Wigner-Seitz radius & $R_{ws}$ & 10.155 $a_0$ & 11.444 $a_0$ \\
    Cubic cell length & $L$ & 16.370 $a_0$ & 18.447 $a_0$ \\
    Spectral resolution & $\delta\omega$ & 7.5 eV; 1 eV & 2.5 eV; 1 eV \\
    Absorbing level & $\tau_a$ & $2s$ & $1s$ \\
    Qubits per dimension & $n_p$ & 10; 11 & 9; 10  \\
    Eigenvalue error of $\tau_a$ & $\delta \varepsilon_{\tau_a}$ & 5.87 eV; 0.73 eV & 2.03 eV; 0.24 eV \\
    Dipole operator & $\hat{O}$ & $\hat{P}$ & $\hat{P}$ \\
    Spectral band & & 954\,--\,1771 eV & Ly$\delta$: 827\,--\,867 eV \\
    & & & Ly$\alpha$: 636\,--\,670 eV \\[5pt]
    \textbf{\textit{Converged Outputs}} & & \\
    Mean ionization & $Z^*$ & 17.450 & 7.493 \\
    Chemical potential & $\mu$ & $-45.983$ Ha & $-39.070$ Ha \\
    Total energy & $E_\text{tot}$ & $-850.664$ Ha & 45.940 Ha \\
    Free-electron density & $\rho_f$ & $2.68\times 10^{22}$ cm$^{-3}$ & $8.05\times 10^{21}$ cm$^{-3}$ \\
    Electron coupling, degeneracy & $\Gamma_{ee}$, $\Theta$ & 0.036, 59.6 & 0.031, 101 \\
    Free, total Debye length & $\lambda_D$, $\lambda_D^\text{tot}$ & 12.0, 2.79 $a_0$ & 19.0, 6.53 $a_0$ \\
    Ion coupling & $\Gamma_{ii}$ & 4.18 & 0.90 \\
    Partition & $\mathcal{P}$ & $n\leq 3$ & $n\leq 2$\\
    Maximum bond dimension & $M$ & 28; 29 & 26; 27 \\
    Orthogonalization probability & $p_\text{orth}$ & 0.9907 & 0.9971 \\
    Kick variance & $\langle \hat{P}^2\rangle$ & 806.3 $a_0^{-2}$ & 50.16 $a_0^{-2}$ \\
    Mean window strength & $\bar{S}^P$ & $1.436$ $a_0^{-2}/\text{Ha}$ & $0.147$; $1.385$ $a_0^{-2}/\text{Ha}$ \\
    \bottomrule
\end{tabular}
    \caption{Input parameters and converged average-atom outputs of the two applications we consider. When two values are separated by a semicolon, they correspond to the two resolutions. The iron inputs are from Refs.~\cite{Bailey:2015a, Pathak:2026a} and the oxygen inputs from Ref.~\cite{Bailey:2025a}. The outputs are from the converged average-atom \texttt{atoMEC} simulation~\cite{Callow:2022a, Callow:2022b} or derived directly from these parameters.}
    \label{tab:physical_parameters}
\end{table}

\subsubsection{Simulation Cell}

The size of the simulation cell is fixed by requiring charge neutrality of a single ion sphere and by the electron density. According to Eq.~\eqref{eq:wigner-seitz}, a neutral sphere of Wigner-Seitz radius $R_\text{ws}$ holds exactly $Z$ electrons at the ambient density~\cite{Feynman:1949a}, meaning $4\pi R_{\text{ws}}^3\rho_e/3=Z$, or
\begin{equation}
    R_\text{ws}=\left(\frac{3Z}{4\pi \rho_e}\right)^{1/3}\,, \qquad \Omega=\frac{4}{3}\pi R_\text{ws}^3\,,
\end{equation}
with the cubic cell volume-matched to the sphere. Here $\rho_e=Z\rho_i$ is the \emph{total} electron density, with $\rho_i=\rho/m_i$ the ion density derived from the mass density $\rho$ and ion mass $m_i$, such that the cell follows either from the measured electron density or ion mass density.

\subsubsection{Resolution and Precision}

Each application targets a spectral band or window $[\omega_\text{min},\omega_\text{max}]$ of width $\delta\omega_\text{band}$. Throughout, we consider two resolutions $\delta\omega$, set by the FWHM of the spectral kernel, and the number of independent resolution points is
\begin{equation}
    N_\text{bin}=\left\lceil\frac{\delta\omega_\text{band}}{\delta\omega}\right\rceil\,.
\end{equation}
As in Ref.~\cite{Pathak:2026a} (without line-shape priors), we target a relative error of $\epsilon_\text{rel}=0.1$ on the dipole strength in each resolution element of mean strength. This error is then divided into its deterministic bias $\epsilon_\text{bias}$ and statistical error $\epsilon_\text{stat}$, which we split linearly,\
\begin{equation}
    \epsilon_\text{rel}=\epsilon_\text{bias}+\epsilon_\text{stat}\,,
\end{equation}
and optimize over below. The total number of shots in Eq.~\eqref{eq:Total_cost} depends on the mean strength $\bar{S}\delta\omega$ in a bin.

\subsubsection{Grid Size}

Since we consider the all-electron simulation, the plane-wave grid must resolve the nuclear cusp of the $s$ orbitals. To determine the error in the energy eigenvalue $\delta\varepsilon_{nl}$, we diagonalize the converged Kohn-Sham potential from the classical solver in a Fourier-Bessel basis truncated at $K=\pi 2^{n_p}/L$. We choose the smallest $n_p$ for which the eigenvalue error of the absorbing level $\tau_a$, the deepest level from which transitions in the window originate, does not exceed the resolution,
\begin{equation}
    n_p=\min\{n_p : |\delta\varepsilon_{\tau_a}(n_p)|\leq\delta\omega\}\,.
\end{equation}
From the converged average-atom simulation, for iron we have $\tau_a=2s$ while for oxygen $\tau_a=1s$. The full electronic system register then contains $3\eta n_p$ qubits.

\subsubsection{Thermal Reference State}

The thermal reference state is obtained from a finite-temperature density functional theory (FTDFT) solver. Using \texttt{atoMEC}~\cite{Callow:2022a, Callow:2022b}, we solve the Mermin-Kohn-Sham equations in an ion-sphere average-atom model to obtain a mean-field thermal reference state. The simulation is run with Dirichlet boundary conditions, a quantum treatment of the unbound states, local-density-approximation (LDA) exchange~\cite{Kohn:1965a}, and the Perdew-Wang (PW92) parameterization of LDA correlation~\cite{Perdew:1992a} without spin polarization. The solutions converge with $n_\text{max}=25$ and $l_\text{max}=100$ on a $3,000$-point radial square-root grid, where $n_\text{max}$ is the number of eigenstates computed for each angular momentum and $l_\text{max}$ is the number of angular momentum channels. We partition the states into their bound and continuum regimes according to Eq.~\eqref{eq:partition} in order to construct the associated MPS. Unless otherwise stated, we include all bound subshells in $\mathcal{P}$ whose occupation per spin-orbital is at least $f_\text{cut}= 2\times 10^{-3}$. These are then loaded onto the $3 n_p$-qubit electron registers as the Gaussian sums in the Fourier-Bessel basis described in Eqs.~\eqref{eq:Fourier-Bessel_wave}--\eqref{eq:exponential_sums}. Each MPS is further compressed via tensor-train rounding~\cite{Oseledets:2011a} to a relative tolerance of $10^{-4}$. The rotation-synthesis error of each orbital is limited to $10^{-3}$, which sets $b_\text{rot}=25$ in Eq.~\eqref{eq:C_MPS_alone}. Finally, we evaluate $\bar{p}_\text{orth}$ from Eq.~\eqref{eq:MPS_succ_prob} to first order for $Z^*$ free electrons with Fermi-Dirac momenta.

\subsubsection{Walk Operator and Phase Estimation}

The one-norm $\lambda$ of Eq.~\eqref{eq:one-norm} is evaluated with the lattice sum $\lambda_\nu$ computed exactly on the grid, and the precision bits $(b_T,b_M)$ of Eq.~\eqref{eq:C_BE} follow from fixing each discretization error of Theorem 4 in Ref.~\cite{Su:2021a} such that their total contribution is less than 10\% of $\delta\omega$. With this block encoding we implement wQPE as described in Sec.~\ref{subsubsec:wQPE}. The DPSS window kernel is parameterized by $\zeta=\text{TBP}/(N_w+1)$ and we choose the time-bandwidth product $\text{TBP}=2.6707$ such that the out-of-band energy is $1-\lambda_\text{max}=10^{-6}$. This fixes the window kernel FWHM at $c_D=5.01$ and the convolution factor $c_\text{conv}=1.388$. From these, Eq.~\eqref{eq:num_window_terms} determines the number of wQPE index qubits $\ell$ and the number of steps in the qubitized walk $N_w$. Both applications satisfy $\lambda_T> 3(\lambda_U+\lambda_V)$, so the same branch structure of $\textsc{prep}_{T,U,V}$ can be used throughout.

\subsubsection{Dipole Perturbation}

We opt to use the velocity-gauge dipole of Sec.~\ref{subsubsec:velocity_gauge}, because in Eq.~\eqref{eq:dipole_ratio}, the computed probabilities for both applications satisfy $p_b^P/p_b^X>1$. Its inputs are the electron momentum density $n(\bm{k})$ of the converged reference state, evaluated from all bound and continuum orbitals of the converged average atom. This fixes $\mathcal{D}_P(t)$ and $\langle \hat{P}^2\rangle$, and we approximate $\|\hat{P}|n\rangle\|^2$ by $\langle\hat{P}^2\rangle$ in the success probability $p_\text{dip}$ in Eq.~\eqref{eq:dipole_prob_estimate}. The mean strength $\bar{S}^P$ which sets $S_b=\bar{S}^P\delta\omega$ in Eq.~\eqref{eq:prob_per_bin}, is computed from the one-body bound-initial transitions of the average atom. We fix the number of qubits storing the phase-gradient state as $b_\text{grad}=20$ throughout. The stencil order $s$ for block encoding the dipole operator, as well as the split over the relative error contributions, are optimized by minimizing $C_\text{tot}$, which gives $s=4$ throughout.

\subsection{Iron Opacity at Z Conditions}
\label{sec:iron_app}

\begin{table}
    \setlength{\tabcolsep}{12pt}

\begin{tabular}{l c c}
    \toprule
     \textbf{Quantity} & $\boldsymbol{\delta\omega=7.5}\textbf{ eV}$ & $\boldsymbol{\delta\omega=1\textbf{ eV}}$ \\
    \midrule
    \textbf{\textit{Algorithm Sampling Parameters}} & & \\
    Total shots ($N_s$) & $6.432\times 10^6$ & $4.824\times 10^7$ \\
    Probability per bin ($p_b$)  & $2.236\times 10^{-5}$ & $2.982\times 10^{-6}$ \\[5pt]
    \textbf{\textit{Toffoli Count per Circuit}} & & \\
    Mean circuit length $(C_\text{tot}/N_s)$ & $2.598\times 10^{11}$ & $8.101\times 10^{12}$ \\
    Maximum circuit length ($C_s$) & $4.966\times 10^{11}$ & $1.550\times 10^{13}$ \\[5pt]
    \textbf{\textit{Subroutine Toffoli Counts}} & & \\
    Hybrid state preparation ($ C_{\psi_\mathcal{C}}/p_\text{orth}$) & $6.386\times 10^{8}$ & $7.083\times 10^{8}$ \\
    1$^\text{st}$ wQPE ($C_\text{wQPE}$) & $2.480\times 10^{11}$ & $7.751\times 10^{12}$ \\
    Dipole perturbation ($C_\text{dip}$) & $2,295$ & $2,462$ \\
    2$^\text{nd}$ wQPE ($p_\text{dip}C_\text{wQPE}$) & $1.119\times 10^{10}$ & $3.497\times 10^{11}$ \\[5pt]
    \textbf{\textit{Total End-to-End Resources}} & & \\
    \textbf{Total Toffolis} \textbf{(}$\mathbf{C_\textbf{tot}}$\textbf{)} & $\mathbf{1.671\times 10^{18}}$ & $\mathbf{3.908\times 10^{20}}$\\
    Logical qubits ($Q$) & $2,593$ & $3,069$ \\
    \bottomrule
\end{tabular}
    \caption{Iron: end-to-end resource estimates for the 7--13~\AA~opacity band at the Z conditions ($k_BT=195\text{ eV}$, $\rho_e=4\times 10^{22}\text{ cm}^{-3}$) of Ref.~\cite{Bailey:2015a} at the optimal stencil order $s=4$, with statistical precision $\epsilon_\text{stat}=0.083$ and spectral bias $\epsilon_\text{bias}=0.017$. The orthogonalization success probability of Eq.~\eqref{eq:MPS_succ_prob} is $p_\text{orth}=0.9907$ and the dipole block encoding success probability of Eq.~\eqref{eq:dipole_prob_estimate} is $p_\text{dip}=0.0451$, which scale the associated subroutine costs. Resources for resolving the quasi-continuum band at two spectral resolutions are reported.}
    \label{tab:resources_iron}
\end{table}

We first estimate the resources for the iron opacity at the conditions of the Z facility experiments~\cite{Bailey:2015a, Pathak:2026a}. At $k_BT=195\text{ eV}$, iron has an open L shell~\cite{Nagayama:2019a}, giving rise to a large number of bound-bound transitions across the 7--13~\AA~X-ray photon band probed at the Z facility~\cite{Bailey:2015a, Nagayama:2016a}, a band that carries a large fraction of the Rosseland weighting function at this temperature. The discrepancies include an under-predicted quasi-continuum below 9~\AA, under-predicted opacity in the windows between lines, and modeled lines that are too narrow~\cite{Nagayama:2019a, Bailey:2015a}. In these spectral regions, no single absorption line dominates; instead the absorption is a sum of overlapping, plasma-broadened wings of many bound-bound lines, together with bound-free and free-free absorption. Whether a more complete treatment of these regions can restore agreement remains an open question. The physical input parameters are those of Ref.~\cite{Pathak:2026a}. The temperature $k_BT=195\text{ eV}$ and electron density $\rho_e=4\times 10^{22}\text{ cm}^{-3}$ correspond to the highest temperature and density Z conditions~\cite{Bailey:2015a, Nagayama:2019a}, which approach the conditions at the base of the solar convection zone~\cite{Bailey:2025a}. The 7--13~\AA~band is the measured range and the $\sim 0.1$~\AA~width of the measured features fixes the target resolution~\cite{Pathak:2026a}. First, we consider $\delta\omega=7.5\text{ eV}$, approximately $10\times$ coarser than the Z opacity spectrometer~\cite{Loisel:2025a}, capable of identifying broad features in the quasi-continuum. We also report resources for $\delta\omega=1\text{ eV}$, capable of resolving physical line-widths in this region, analogous to the target wavelength resolution of Ref.~\cite{Pathak:2026a}. The full set of parameters is summarized in Table~\ref{tab:physical_parameters}. Using these parameters and the algorithm presented in Sec.~\ref{sec:quantum_algorithm}, we compile end-to-end logical resource estimates for this application.

Collecting the contributions from Eqs.~\eqref{eq:C_MPS},~\eqref{eq:C_QPE}, and~\eqref{eq:C_LCU_P} in Eq.~\eqref{eq:Total_cost} at the optimal stencil order $s=4$ determines $p_\text{dip}$ and $N_s$. These parameters, the contributions of each step, and total Toffoli gate requirements are presented in Table~\ref{tab:resources_iron}. The first instance of wQPE dominates (95\% of $C_\text{tot}$), since the second instance of wQPE is suppressed by $p_\text{dip}$. The hybrid state preparation (0.25\% of $C_\text{tot}$) and the dipole perturbation ($<10^{-7}$ of $C_\text{tot}$) are both subleading. Of the 2,593 logical qubits (see Eq.~\eqref{eq:logical_qubits}) to resolve at $\delta\omega=7.5\text{ eV}$, 780 form the system register and $1,813$ are ancillas needed for the qubitized walk operator, dominated by the computation and multiplication of $|\nu|^2$.

While the linear-response algorithm we present here and the fully quantized scattering algorithm of Ref.~\cite{Pathak:2026a} target the same quantity, a rigorous resource comparison cannot be made on equal footing as the algorithms target fundamentally different physical processes to obtaining the opacity. Ref.~\cite{Pathak:2026a} performs a \emph{direct} calculation of opacity by measuring photon transmission probabilities when scattering an incoming wavepacket off of the atom while our approach \emph{indirectly} computes opacity through the linear response of the dipole induced by a classical electromagnetic field. The main qualitative differences arise in the compilation overheads. First, we note that as the photon occupancy $\Lambda$ is increased in Ref.~\cite{Pathak:2026a}, the number of shots decreases, whereas in Eq.~\eqref{eq:Total_cost}, we have $N_s\propto 1/p_b$ fixed by the target resolution alone. On the other hand, the simplified computational structure of the linear-response formulation leads to shorter quantum circuits than Ref.~\cite{Pathak:2026a}. The tradeoff is therefore between the circuit depth and number of shots, with our approach favoring smaller circuit depths, a particularly important feature when accounting for logical error rates in hardware.

\subsection{Oxygen Opacity at Z Conditions}
\label{sec:oxygen_app}

We next apply the same algorithm, without modification, to the oxygen opacity measurements of Ref.~\cite{Bailey:2025a}. In this case, the physical input parameters are the plasma conditions inferred from the silicon K-shell diagnostic lines of the SiO$_2$ samples, fixing a temperature $k_BT=148\text{ eV}$ and a total electron density $\rho_e=8.6\times 10^{21}\text{ cm}^{-3}$. Although slightly lower than the physical temperature and density at the base of the convection zone, the measured bound-free opacity over the 7--14~\AA~spectral band agrees to within about 10\% with existing opacity models. The discrepancies here instead appear near the hydrogen-like photoionization threshold and in specific lines. Since Ref.~\cite{Bailey:2025a} obtains the oxygen opacity from the measured optical depth per oxygen areal density, we model a pure oxygen plasma at the measured electron density and neglect silicon, which aligns with results of Ref.~\cite{Starrett:2024a}.

The Ly$\delta$ line ($1s\to 5p$, 14.82~\AA) is more prominent in the data than in most models, suggesting that the models over-predict the delocalization of the $n=5$ level into the continuum, the line broadening, or both~\cite{Bailey:2025a}. The Ecker-Kr\"oll model~\cite{Ecker:1963a} merges the Ly$\delta$ line with the continuum, inconsistent with measurement, while the Stewart-Pyatt model~\cite{Stewart:1966a} agrees with the data, and using the former would lower the Rosseland mean opacity at the base of the convection zone by about 5\%~\cite{Bailey:2025a}. For the Ly$\alpha$ line ($1s\to2p$, 18.97~\AA), the predicted opacities vary widely, with the Opacity Project (OP)~\cite{Seaton:1994a} over-predicting the data and exceeding other models like OPAS~\cite{Blancard:2012a} and TOPAZ~\cite{Iglesias:2003a}, though the models do agree both with each other and the data for the Ly$\beta$ and Ly$\gamma$ lines. Satellites to the Ly$\alpha$ line are also present in the data, and are only well-represented by two (ATOMIC and SCO-RCG) of the seven models~\cite{Bailey:2025a}. Finally, independent excited-state methods that treat electrons self-consistently predict an opacity at 14~\AA\:that is 9--11\% above the OPLIB tables~\cite{Colgan:2016a} along the 0.03 g/cm$^{3}$ isochore~\cite{Starrett:2024a}.

In contrast to iron, rather than a broad band we target two spectral windows, each centered on a line for which Ref.~\cite{Bailey:2025a} reports a discrepancy. Since each of these differences involves a single line at a known position, the spectral window that must be resolved is narrow. The Ly$\delta$ window, 14.3--15.0~\AA, contains the Ly$\delta$ line $(1s\to 5p)$ at 14.82~\AA, the higher members of the Lyman series, and their merging into the continuum near the hydrogen-like photoionization threshold, thus testing continuum lowering. The Ly$\alpha$ window, 18.5--19.5~\AA, contains the Ly$\alpha$ line ($1s\to2p$) at 18.97~\AA~and the region of its satellites, and so tests the broadening. We again consider two resolutions: $\delta\omega=2.5\text{ eV}$, corresponding to the Voigt broadening applied to the excited-state spectra of Ref.~\cite{Starrett:2024a}, and $\delta\omega=1\text{ eV}$, comparable to the spectral resolution of the Z spectrometer in Ref.~\cite{Bailey:2025a}. The input and converged output parameters are summarized in Table~\ref{tab:physical_parameters}.

Evaluating the costs of Sec.~\ref{sec:quantum_algorithm} at these parameters with PennyLane~\cite{Bergholm:2018a}, we again compute $p_\text{dip}$ and $N_s$, and report them, together with the contributions from the individual subroutines, and total Toffoli gate and qubit counts in Table~\ref{tab:resources_oxygen}. The dominant cost remains wQPE, with state preparation and the dipole perturbation negligible in comparison. Since the per-shot costs are the same for both the Ly$\delta$ and Ly$\alpha$ windows, only the number of shots, through the mean strength $\bar{S}$, changes the resource requirements.

\begin{table}
    \setlength{\tabcolsep}{10pt}

\begin{tabular}{l c c c c}
        \toprule
        & \multicolumn{2}{c}{$\boldsymbol{\delta\omega = 2.5\textbf{ eV}}$} & \multicolumn{2}{c}{$\boldsymbol{\delta\omega = 1\textbf{ eV}}$} \\
        \cmidrule(lr){2-3} \cmidrule(lr){4-5}
        \textbf{Quantity} & \textbf{Ly}$\boldsymbol{\delta}$ & \textbf{Ly}$\boldsymbol{\alpha}$ & \textbf{Ly}$\boldsymbol{\delta}$ & \textbf{Ly}$\boldsymbol{\alpha}$ \\
        \midrule
        
        \multicolumn{5}{l}{\textbf{\textit{Algorithm Sampling Parameters}}} \\
        Total shots ($N_{s}$) & $9.950 \times 10^{6}$ & $1.058 \times 10^{6}$ & $2.487 \times 10^{7}$ & $2.646 \times 10^{6}$ \\
        Probability per bin ($p_b$) & $1.444 \times 10^{-5}$ & $1.357 \times 10^{-4}$ & $5.775 \times 10^{-6}$ & $5.429 \times 10^{-5}$ \\
        [5pt]
        
        \multicolumn{5}{l}{\textbf{\textit{Toffoli Count per Circuit}}} \\
        Mean circuit length ($C_{\text{tot}}/N_s$) & \multicolumn{2}{c}{$2.308 \times 10^{10}$} & \multicolumn{2}{c}{$2.513 \times 10^{11}$} \\
        Maximum circuit length ($C_{s}$) & \multicolumn{2}{c}{$4.378 \times 10^{10}$} & \multicolumn{2}{c}{$4.772 \times 10^{11}$} \\
        [5pt]
        
        \multicolumn{5}{l}{\textbf{\textit{Subroutine Toffoli Counts}}} \\
        Hybrid state preparation ($C_{\psi_{\mathcal{C}}}/p_{\text{orth}}$) & \multicolumn{2}{c}{$5.834 \times 10^{7}$} & \multicolumn{2}{c}{$6.748 \times 10^{7}$} \\
        $1^{\text{st}}$ wQPE ($C_{\text{wQPE}}$) & \multicolumn{2}{c}{$2.186 \times 10^{10}$} & \multicolumn{2}{c}{$2.386 \times 10^{11}$} \\
        Dipole perturbation ($C_{\text{dip}}$) & \multicolumn{2}{c}{$1,142$} & \multicolumn{2}{c}{$1,237$} \\
        $2^{\text{nd}}$ wQPE ($p_{\text{dip}}C_{\text{wQPE}}$) & \multicolumn{2}{c}{$1.161 \times 10^{9}$} & \multicolumn{2}{c}{$1.267 \times 10^{10}$} \\
        [5pt]
        
        \multicolumn{5}{l}{\textbf{\textit{Total End-to-End Resources}}} \\
        \textbf{Total Toffolis (}$\boldsymbol{C_{\textbf{tot}}}$\textbf{)} & $\mathbf{2.296 \times 10^{17}}$ & $\mathbf{2.442 \times 10^{16}}$ & $\mathbf{6.251 \times 10^{18}}$ & $\mathbf{6.649 \times 10^{17}}$ \\
        Logical qubits ($Q$) & \multicolumn{2}{c}{1,711} & \multicolumn{2}{c}{2,051} \\
        \bottomrule
    \end{tabular}
    \caption{Oxygen: end-to-end resource estimates for the Ly$\delta$ and Ly$\alpha$ windows at the Z conditions ($k_BT=148\text{ eV}$, $\rho_e=8.6\times 10^{21}\text{ cm}^{-3}$) of Ref.~\cite{Bailey:2025a} at the optimal stencil order $s=4$, with statistical precision $\epsilon_\text{stat}=0.083$ and spectral bias $\epsilon_\text{bias}=0.017$. The orthogonalization success probability of Eq.~\eqref{eq:MPS_succ_prob} is $p_\text{orth}=0.9971$ and the dipole block encoding success probability of Eq.~\eqref{eq:dipole_prob_estimate} is $p_\text{dip}=0.0531$, which scale the associated subroutine costs. Per-shot costs are the same for both windows, and all costs are evaluated in PennyLane~\cite{Bergholm:2018a}.}
    \label{tab:resources_oxygen}
\end{table}

\section{Summary and Outlook}
\label{sec:conclusion}

We have presented an end-to-end fault-tolerant quantum algorithm to calculate the frequency-resolved opacity of hot dense plasmas in the linear-response formulation. In contrast to the fully quantized scattering approach of Ref.~\cite{Pathak:2026a} that computes the photon transmission probability, the linear-response formalism obtains the opacity by sampling the dipole strength of the transitions induced by the dipole operator. Unlike zero-temperature spectroscopy~\cite{Fomichev:2024a,Fomichev:2025a,Kunitsa:2025a}, the dipole strength at finite temperature is spread over many transitions, which makes standard time-series analyses costly. Instead, we measure dipole-induced frequency counts directly to build the spectrum. This required several new subroutines that may be useful independently.

First, we presented a hybrid state preparation routine, where the thermal wavefunctions of the classical average-atom solver were partitioned into bound and continuum levels. Bound levels were mapped onto an MPS and loaded using the techniques of Ref.~\cite{Huggins:2025a}, which we extended to grid-based orbitals by decomposing each radial function into a sum of Gaussians, yielding a cost that is polylogarithmic in the number of grid points rather than linear, as with Givens-rotation state preparation~\cite{Rubin:2024a, Pathak:2026a}. Continuum levels were loaded as orthogonalized plane waves. Because the loaded reference state is far from an eigenstate of the electronic Hamiltonian, rather than applying an eigenstate filter, we implemented wQPE with a DPSS window~\cite{Kristjuhan:2026a} to project into a window near an eigenstate $|n\rangle$ and record the initial energy $E_n$.

We then applied the dipole operator with a stencil block encoding. Namely, we constructed an LCU of dipole phase kicks by employing a central-difference stencil that linearizes the sine of the dipole operator. While efficient for the specific dipole operators we described here, such a block encoding is more broadly applicable to any Hermitian operator $\hat{O}$ whose unitary $e^{i\alpha\hat{O}}$ is efficiently implementable. Finally, a second application of wQPE on the dipole-perturbed state recorded the final energy $E_f$, and thus $\omega=E_f-E_n$, which is used to compute the dipole strength spectrum. Since the shots are independent, they may be run in parallel on quantum hardware.

Each step of the algorithm was optimized and analytic cost estimates were provided for each subroutine for the opacities of iron and oxygen at the conditions of the Z experiments. We evaluated the logical-qubit and Toffoli counts at two spectral resolutions for each element, both analytically and in PennyLane~\cite{Bergholm:2018a}. In the case of iron, the goal was to resolve the quasi-continuum region, while for oxygen it was to resolve the windows around absorption line peaks, both of which show persistent discrepancies between measurements and models~\cite{Bailey:2015a, Nagayama:2016a, Bailey:2025a, Starrett:2024a}. We discussed how our approach relates to prior work~\cite{Pathak:2026a}, which calculates the same quantity in the fully quantized scattering formulation. We observed a tradeoff in circuit depth versus number of shots between the two approaches, with ours favoring shorter circuits, an important quality when considering logical error rates of quantum hardware.

Further end-to-end cost reductions are needed. One possible route is to employ pseudopotentials; the configuration probabilities are known classically, and dictate which subshells dominate in the target spectral band, so a nonlocal pseudopotential~\cite{Berry:2024a} or projector-augmented-wave treatment~\cite{Ivanov:2025a} could reduce the grid size without eliminating absorption. The difficulty in this formalism is to incorporate these features while preserving the accuracy of the dipole operator. Importance sampling of weak spectral regions or line-shape priors, as in Ref.~\cite{Pathak:2026a}, could further reduce the number of shots, though possibly at some cost in precision. Higher-accuracy simulations could also be established by including the ion microfield, Stark broadening effects~\cite{Gigosos:1996a}, and neighboring ions~\cite{Iglesias:1983a}, or by replacing the mean-field reference ensemble with a correlated one, though at significant costs to the algorithm runtime.

Finally, we note that our quantum algorithm can be used more broadly than the weakly coupled regime we consider here for hot dense plasmas, though the classical solver must be modified. Our justification of the average-atom reference relied on $\Gamma_{ee}\ll 1$ and $\Theta\gg 1$, as was the case for iron and oxygen at conditions near the base of the convection zone. For warm dense matter at higher densities, such as the compressed ablators in inertial confinement fusion~\cite{Fletcher:2014a, Kraus:2016a, Hu:2017a, Hu:2018a}, bound orbitals reach the boundary of the ion sphere and an average-atom model will distort the continuum states that our sampling relies on. The remainder of the quantum algorithm presented here still applies, though, since the relevant subroutines are all defined on the periodic grid, and we defer detailed resource estimates for such warm dense matter to future work.
\vfill
\section*{Acknowledgments}
We thank Juan Miguel Arrazola, Andrew Baczewski, Alina Kononov, Shivesh Pathak, and Peter Rosenberg for helpful discussions and for feedback on the manuscript as a whole.

\bibliographystyle{apsrev4-1}
\bibliography{refs}

\newpage
\appendix

\section{Notation}
\begin{table*}[!htbp]
    \par
\begingroup
\centering
\footnotesize
\renewcommand{\arraystretch}{1.0}
\setlength{\tabcolsep}{3pt}
\begin{adjustbox}{max totalsize={\textwidth}{0.86\textheight}}
\begin{minipage}{\textwidth}
\noindent
\begin{minipage}[t]{0.49\linewidth}
\vspace{0pt}
\begin{tabular}{p{0.28\linewidth} p{\dimexpr0.72\linewidth-4\tabcolsep-3\arrayrulewidth\relax} }
\toprule
    Symbol & \raggedright Definition \tabularnewline
    \midrule
    $\alpha$ & \raggedright Kick strength of dipole operator. \tabularnewline
    $a_j$ & \raggedright Stencil coefficients in dipole block encoding. \tabularnewline
    $\mathcal{B}$ & \raggedright Set of bound electron levels. \tabularnewline
    $B_{\text{spec}}$, $B_{\text{tot}}$ & \raggedright Spectral and total bias of the dipole perturbation. \tabularnewline
    $b$ & \raggedright Frequency bin. \tabularnewline
    $b_{\text{rot}}$, $b_\text{grad}$ & \raggedright MPS rotation and phase-gradient qubits. \tabularnewline
    $\mathcal{C}$ & \raggedright Sampled thermal reference configuration. \tabularnewline
    $C_A$ & \raggedright Cost, in Toffoli gates, of an algorithmic (sub)routine $A$. \tabularnewline
    $c_D$, $c_\text{conv}$ & \raggedright DPSS window and convolution constants. \tabularnewline
    $\Gamma_{ee}$ & \raggedright Electron coupling parameter. \tabularnewline
    $\mathcal{D}_X(t)$, $\mathcal{D}_P(t)$ & \raggedright In-band length and velocity gauge attenuation of a kick of strength $t$. \tabularnewline
    $d$ & \raggedright Transition width of dipole window function. \tabularnewline
    $\Delta$, $\Delta k$ & \raggedright Lattice spacing $\Delta=L/2^{n_p}$ and reciprocal lattice spacing $\Delta k=2\pi/L$. \tabularnewline
    $\delta\omega$ & \raggedright Target spectral resolution and width of bin $b$. \tabularnewline
    $\delta\omega_{\text{band}}$ & \raggedright Width of the target spectral band. \tabularnewline
    $\mathcal{E}$ & \raggedright Set of excluded bound orbitals. \tabularnewline
    $E_n$, $E_f$ & \raggedright Initial and final wQPE energy estimates. \tabularnewline
    $E_{\mathcal{C}}$ & \raggedright Mean energy of sampled configuration $\mathcal{C}$. \tabularnewline
    $\varepsilon_{nl}$ & \raggedright Classically converged energy eigenvalue of level $(n,l)$. \tabularnewline
    $\varepsilon_{\text{cut}}$ & \raggedright Energy cutoff in the bound/continuum partition. \tabularnewline
    $\epsilon_{\text{stat}}$, $\epsilon_{\text{bias}}$ & \raggedright Statistical and bias errors contributing linearly to total simulation error. \tabularnewline
    $\epsilon_{\text{rel}}$ & \raggedright Target relative error per bin. \tabularnewline
    $f_{nl}$ & \raggedright Classically converged Fermi-Dirac occupation of level $(n,l)$. \tabularnewline
    $f_\text{cut}$ & \raggedright Occupation cutoff of the partition $\mathcal{P}$. \tabularnewline
    $f_s$ & \raggedright Stencil function. \tabularnewline
    $\mathbb{G}$ & \raggedright Momentum grid. \tabularnewline
    $\eta$, $\eta_b$, $\eta_f$ & \raggedright Total, bound, and free number of electrons. \tabularnewline
    $H_{\text{el}}$ & \raggedright First-quantized electronic Hamiltonian. \tabularnewline
    $H_s$ & \raggedright The $s$th harmonic number and one-norm of the stencil block encoding. \tabularnewline
    $\Theta$ & \raggedright Degeneracy parameter. \tabularnewline
    $\mathcal{K}_\sigma$ & \raggedright Set of continuum momenta of spin $\sigma$. \tabularnewline
    $K$ & \raggedright Per-axis momentum cutoff $K=\pi/\Delta$. \tabularnewline
    $\bm{k}_j$ & \raggedright Momentum of electron $j$. \tabularnewline
    $\kappa(\omega)$ & \raggedright Frequency-resolved opacity coefficient. \tabularnewline
    $\kappa_{nl}$ & \raggedright Inverse decay length of level $(n,l)$. \tabularnewline
    $L$ & \raggedright Simulation cell length $L=\Omega^{1/3}$. \tabularnewline
    $\ell$ & \raggedright Number of wQPE index qubits. \tabularnewline
    $\Lambda$ & \raggedright Maximum photon occupancy in Ref.~\cite{Pathak:2026a}. \tabularnewline
    $\lambda$ & \raggedright One-norm of the Hamiltonian. \tabularnewline
    $\lambda_T$, $\lambda_U$, $\lambda_V$ & \raggedright Kinetic, nuclear, and Coulomb one-norms. \tabularnewline
\bottomrule
    \end{tabular}
\end{minipage}%
\hfill
\begin{minipage}[t]{0.49\linewidth}
\vspace{0pt}
\begin{tabular}{p{0.28\linewidth} p{\dimexpr0.72\linewidth-4\tabcolsep-3\arrayrulewidth\relax} }
\toprule
    Symbol & \raggedright Definition \tabularnewline
    \midrule
    $\lambda_\nu$ & \raggedright Lattice sum $\sum_{\boldsymbol{\nu}\in\mathbb{G}_0} \|\boldsymbol{\nu}\|^{-2}$. \tabularnewline
    $M$ & \raggedright Bond dimension of MPS. \tabularnewline
    $\mu$ & \raggedright Chemical potential. \tabularnewline
    $N$ & \raggedright Number of grid points $N=2^{3n_p}$. \tabularnewline
    $N_{s}$ & \raggedright Number of shots. \tabularnewline
    $N_{\text{bin}}$ & \raggedright Number of frequency bins. \tabularnewline
    $N_g$ & \raggedright Number of Gaussians in expansion of radial wavefunction. \tabularnewline
    $N_w$ & \raggedright Number of walk steps in windowed quantum phase estimation. \tabularnewline
    $n_p$ & \raggedright Per-axis number of qubits storing the electronic momentum. \tabularnewline
    $n_b$ & \raggedright Number of frequencies counted in bin $b$. \tabularnewline
    $\mathcal{P}$ & \raggedright Partition of bound and continuum electron orbitals. \tabularnewline
    $\hat{P}$ & \raggedright Total dipole momentum operator. \tabularnewline
    $p_b$ & \raggedright Probability that a frequency falls within a bin $b$. \tabularnewline
    $p_{\text{dip}}$ & \raggedright Success probability of block encoding the dipole operator. \tabularnewline
    $p_{\text{orth}}$ & \raggedright Success probability of orthogonalizing continuum momenta. \tabularnewline
    $Q$ & \raggedright Total number of logical qubits.\tabularnewline
    $\mathcal{R}$ & \raggedright Set of continuum resonances. \tabularnewline
    $R$ & \raggedright Reflection operator. \tabularnewline
    $R_{\text{ws}}$ & \raggedright Wigner-Seitz radius. \tabularnewline
    $R_{nl}$ & \raggedright Radial wavefunction of level $(n,l)$. \tabularnewline
    $r_c$ & \raggedright Cutoff radius of dipole window function. \tabularnewline
    $\rho$, $\rho_e$, $\rho_f$, $\rho_i$ & \raggedright Mass, total electron, free electron, and ion number densities. \tabularnewline
    $\mathcal{S}$ & \raggedright Set of occupied bound spin-orbitals in a configuration. \tabularnewline
    $S(\omega), S_b$ & \raggedright Frequency-resolved and bin-integrated dipole strength. \tabularnewline
    $S_{lm}$ & \raggedright Real solid harmonic of level $(l,m)$. \tabularnewline
    $s$ & \raggedright Stencil order. \tabularnewline
    $\sigma(\omega)$ & \raggedright Photoabsorption cross section. \tabularnewline
    $T$ & \raggedright Temperature. \tabularnewline
    $t_{\text{QPE}}$ & \raggedright Effective evolution time of wQPE. \tabularnewline
    $\tau_a$ & \raggedright Absorbing level. \tabularnewline
    $U_{H_{\text{el}}}$ & \raggedright Block encoding of the electronic Hamiltonian. \tabularnewline
    $W$ & \raggedright Qubitized walk operator. \tabularnewline
    $w$ & \raggedright Window function applied in length gauge of dipole operator. \tabularnewline
    $\hat{X}$, $\tilde{X}$ & \raggedright Bare and windowed total position dipole operator. \tabularnewline
    $Y_{lm}$ & \raggedright Angular wavefunction (spherical harmonic) of level $(l,m)$. \tabularnewline
    $Z$, $Z^*$ & \raggedright Nuclear charge and mean ionization. \tabularnewline
    $\zeta$ & \raggedright Half-width of wQPE window. \tabularnewline
    $\Omega$ & \raggedright Volume of simulation cell. \tabularnewline
    $\omega$ & \raggedright Frequency. \tabularnewline
    $\omega_b$ & \raggedright Center of bin $b$. \tabularnewline
    \bottomrule
\end{tabular}
\end{minipage}
\end{minipage}
\end{adjustbox}
\par
\endgroup

    \caption{Notation and definitions of commonly used symbols.}
    \label{tab:notation}
\end{table*}
\newpage

\section{Constructing Plane-Wave MPS of Slater-Type Orbitals}
\label{app:plane-wave-MPS}

In first quantization, each of the $\eta$ electrons is encoded in its own register of $3n_p$ qubits, indexing the $N=2^{3n_p}$ plane waves in a cubic cell of volume $\Omega$~\cite{Su:2021a, Rubin:2024a, Babbush:2023a}. Enlarging the cell incurs only a logarithmic overhead in the basis size for every algorithmic subroutine except initial state preparation. Standard preparation algorithms build the Slater determinant using Givens rotations in second quantization before mapping it to first quantization, which scales linearly in $N$~\cite{Huggins:2025a, Rubin:2024a, Babbush:2023a}. To avoid this scaling, Ref.~\cite{Huggins:2025a} writes each occupied orbital, expressed as a linear combination of Gaussians, as a matrix product state (MPS) on an electron register, which is then loaded via a quantum circuit~\cite{Schon:2005a, Perez:2007a} with complexity $\tilde{\mathcal{O}}(n_p M^{3/2})$, in terms of the MPS bond dimension $M$. Each orbital is then combined into an antisymmetric state across all registers~\cite{Huggins:2025a}. 

Since the physical conditions in the interior of the Sun require a classical Mermin-Kohn-Sham equation solver whose orbitals are not Gaussian, we cannot directly make use of the efficient MPS state preparation of Ref.~\cite{Huggins:2025a}, which requires a Gaussian basis set as input. Here we demonstrate that one can achieve polylogarithmic scaling in the grid size, as in Ref.~\cite{Huggins:2025a}, but with a small additional grid-dependent overhead. However, an optional momentum truncation can remove this dependence as well, if desired.

The same MPS approach of Ref.~\cite{Huggins:2025a} applies equally well to a momentum-space description of the orbital. For a spherically symmetric average-atom model, the radial component is approximated by a rational function of $k^2$ that possesses a single pole at $k^2=-\kappa^2$ (see Definition~\ref{def:class-H_orbitals}), which has an equivalent representation as a linear combination of Slater-type orbitals with a common exponent $\kappa$. The resulting plane-wave MPS has a bond dimension scaling linearly in $n_p$ and polylogarithmically in the inverse precision (see Theorem~\ref{thm:bond_dimension}), such that the state-loading cost is polylogarithmic in $N$.

First, suppose each spatial axis of the first-quantized momentum grid for a cubic cell of side-length $L$ is encoded in $n_p\geq 2$ qubits. Following Ref.~\cite{Huggins:2025a}, the register $|s,u_2,\ldots,u_{n_p}\rangle$ of one axis stores the signed integer $i=(-1)^s\mu$ with magnitude $\mu=\sum_{j=2}^{n_p} 2^{n_p-j}u_j$. We fix the $s=1$, $\mu=0$ state, corresponding to $-0$, to carry zero amplitude. The momentum grid $\mathbb{G}$ is defined by the vectors $\bm{k}=\Delta k(i_x,i_y,i_z)$ with $\Delta k=2\pi/L$ and $|i_d|\leq 2^{n_p-1}-1$. The maximum momentum per spatial dimension $K=2^{n_p-1}\Delta k=\pi 2^{n_p}/L$ ensures that $|\bm{k}|^2<3 K^2$.

For a vector $V$ defined on the $2^{3n_p}$ states, we denote the rank of its matricization across a cut $c$ between two consecutive qubits by rank$_c V$, such that its bond dimension is $M[V]=\max_c\text{rank}_cV$~\cite{Grasedyck:2010a, Huggins:2025a}. We use $\|\cdot\|$ to denote the $\ell^2$-norm of a vector and $D(V,V')=(1-|\langle V|V'\rangle|^2/(\|V\|^2\|V'\|^2))^{1/2}$ to denote the trace distance between the normalized states $V/\|V\|$ and $V'/\|V'\|$. If $\theta\in[0,\pi/2]$ is the angle between $V$ and $V'$, then $D=\sin\theta$.

There are two simple facts we will make use of throughout this Appendix:
\begin{enumerate}[label=(P\arabic*)]
    \item \label{P1} At every cut $c$, rank$_c(V+V')\leq\text{rank}_cV+\text{rank}_cV'$ and $\text{rank}_c(V\odot V')\leq \text{rank}_c V\cdot \text{rank}_cV'$ with $\odot$ denoting elementwise multiplication. Moreover, if we write $V=\sum_{i\leq r} a_i\otimes b_i$ and $V'=\sum_{i'\leq r'} a_{i'}'\otimes b_{i'}'$ across a cut, then $V\odot V'=\sum_{i,i'}(a_i\odot a_{i'}')\otimes (b_i\odot b_{i'}')$.
    \item \label{P2} The trace distance satisfies $D(V,V')\leq \|V-V'\|/\|V\|$.
\end{enumerate}

We also define a class of functions that will be considered throughout. This class includes the Kohn-Sham-type orbitals we consider here, up to an approximation error $\epsilon_H$, but applies more generally to any orbital whose radial component is the product of a polynomial and a single exponential, \emph{i.e.}, Slater-type orbitals with a common exponent.

\begin{defn}[Class-$\mathcal{H}$ Orbitals]
    For integers $l\geq 0$ and $J\geq l+2$ and a real $\kappa>0$, the class $\mathcal{H}_l(\kappa,J)$ consists of the functions
    \begin{equation*}
        A_H(k)=\sum_{j=l+2}^J \frac{b_j}{(k^2+\kappa^2)^j}\,,\qquad A_H^\textup{abs}(k)\equiv\sum_{j=l+2}^J\frac{|b_j|}{(k^2+\kappa^2)^j}\,,
    \end{equation*}
    for $b_j\in\mathbb{R}$. These are rational functions of $k^2$ that decay at least as fast as $k^{-2(l+2)}$ and have a single pole at $k^2=-\kappa^2$ of order at most $J$ with momentum amplitude singularities at $k=\pm i\kappa$.
    \label{def:class-H_orbitals}
\end{defn}

Given $A_H\in\mathcal{H}_l(\kappa,J)$ and a real solid harmonic $S_{lm}$, the wavefunction $\Phi_H=A_H S_{lm}$ is the plane-wave representation of a Slater-type orbital with angular momentum $l$, common exponent $\kappa$, and principal quantum number $n\leq J-1$. This structure extends to many other physically relevant systems, including, but not limited to, hydrogenic orbitals~\cite{Podolsky:1929a} and envelope functions in solids~\cite{Wannier:1937a, Elliott:1957a}, Coulomb Sturmians~\cite{Avery:2012a}, Roothaan-Hartree-Fock orbitals~\cite{Clementi:1974a}, and core orbitals relevant to X-ray absorption~\cite{Fomichev:2024a, Fomichev:2025a}. The wavefunction $\Phi_H$ is a vector on $\mathbb{G}$, with $A_H$ evaluated at $k=|\bm{k}|$. For bound-level energies $\varepsilon_{nl}<0$, we take $\kappa=\sqrt{2|\varepsilon_{nl}|}$ in atomic units, corresponding to the decay rate of a bound orbital at that energy. There is also a scaling prefactor in the precision, $\Lambda_b\equiv \|A_H^\text{abs}S_{lm}\|/\|\Phi_H\|\geq 1$, induced by cancellation in terms with opposite signs, with equality when all $b_j$ have the same sign. 

We will now prove an upper bound on the bond dimension for constructing an MPS of a class-$\mathcal{H}$ function. The bound itself consists of a product of three independent factors, each of which we bound in the following lemmas. The three contributions arise from the angular components $S_{lm}$ (Lemma~\ref{lem:angular}), the number of Gaussians $N_g$ needed to represent the radial component (Lemma~\ref{lem:exponential_sums}), and the rank of one Gaussian on the axis being cut (Lemma~\ref{lem:gaussian}). Theorem~\ref{thm:bond_dimension} then combines these factors using~\ref{P1}.

\begin{lemma}[Angular Factor]
    Let $S_{lm}$ be a real solid harmonic of degree $l$ evaluated at every state through $k_d=(-1)^{s_d}\Delta k \mu_d$. Then $\textup{rank}_cS_{lm}\leq l+1$ at every cut not interior to the $y$ block and $\textup{rank}_cS_{lm}\leq\lfloor(l+2)^2/4\rfloor$ at cuts interior to the $y$ block. Therefore, $M[S_{lm}]\leq \lfloor(l+2)^2/4\rfloor$.
    \label{lem:angular}
\end{lemma}

\begin{proof}
    First, note that $S_{lm}$ has definite parity $\pi_d=\pm 1$ in each coordinate $d$ so $S_{lm}(\bm{k})=\prod_d \pi_d^{s_d}P(\mu_x,\mu_y,\mu_z)$ with $P(\boldsymbol{\mu})\equiv S_{lm}(\Delta k\boldsymbol{\mu})$ a homogeneous polynomial of degree $l$ in the unsigned magnitudes. The sign factor has rank one at every cut, so from \ref{P1}, it suffices to bound the ranks of $P$.

    For a cut interior to axis $d$, the magnitude decomposes exactly as $\mu_d=\mu_d^<+\mu_d^>$ where $\mu_d^<$ ($\mu_d^>$) is the magnitude of the bits to the left (right) of the cut~\cite{Grasedyck:2010a}. Consider a cut interior to the $x$ block or between the $x$ and $y$ blocks. Then $P=\sum_{a\leq l} \mu_x^a P_{l-a}(\mu_y,\mu_z)$ and $\mu_x^a$ places the left factors in $\text{span}\{(\mu_x^<)^a\}_{a\leq l}$ which is at most an $(l+1)$-dimensional subspace. Thus $\text{rank}_c P=\text{rank}_cS_{lm}\leq l+1$. Cuts interior to the $z$ block, or between the $y$ and $z$ blocks, yield the same bound.

    Now consider a cut interior to the $y$ block. Grouping the terms by the degree $t=j+c$ of the right factor $(\mu_y^>)^j\mu_z^c$, we expand the polynomial as $P=\sum_{t=0}^l\sum_{j+c=t}(\mu_y^>)^j\mu_z^c L_{jc}(\mu_x,\mu_y^<)$ where $L_{jc}$ is a homogeneous polynomial of degree $l-t$. For fixed $t$, the $t+1$ right monomials pair with the left factors $L_{jc}$, which lie in the $(l-t+1)$-dimensional space of homogeneous polynomials of degree $l-t$ in $(\mu_x,\mu_y^<)$, which together contribute a rank at most $\min(t+1,l-t+1)$. Therefore, $\text{rank}_cP=\text{rank}_c S_{lm}\leq \sum_{t=0}^l \min(t+1,l-t+1)=\lfloor (l+2)^2/4\rfloor$ and $M[S_{lm}]\leq \lfloor (l+2)^2/4\rfloor$.
\end{proof}

While a polynomial of degree $l$ in a binary-encoded variable has a tensor-train rank at most $l+1$ at every cut~\cite{Grasedyck:2010a}, the solid harmonic $S_{lm}$ is \emph{not} a product of one-dimensional functions, so a cut interior to the middle ($y$ block), separates monomials coupled to both neighboring axes. This is in contrast to the Gaussian construction of Ref.~\cite{Huggins:2025a}, whose prefactors do form products and have unit rank between axes. We also note that definite parity holds only for \emph{real} solid harmonics. When $Y_{lm}$ is complex, we must first write it as a linear combination of two real harmonics, for which~\ref{P1} dictates scaling the upper bound by a factor of $2$ 

\begin{lemma}[Exponential Sums Factor]
    Let $a,X>0$, let $1\leq J_1\leq J_2$ be integers, and let $\epsilon\in(0,1)$. Let $u$ be the unique root in $(J_2,\infty)$ of $u-J_2\ln(eu/J_2)=\ln(8/\epsilon)$. Set $h=\pi^2/u$, $V_1=-\ln(4/\epsilon)/J_1$, and $V_2=\ln(2\ln(2^{J_2+2}/\epsilon))$, and define
    \begin{equation*}
        N_g=\left\lceil\frac{\ln(1+X/a)-V_1+V_2}{h}\right\rceil+1\,,\qquad \alpha_g=\frac{e^{V_1+(g-1)h}}{X+a}\,,\qquad w_{g,j}=\frac{h\alpha_g^j e^{-a\alpha_g}}{\Gamma(j)}>0\,,
    \end{equation*}
    for integers $g\in[1,N_g]$. Then for every integer $j\in[J_1,J_2]$ and every $x\in[0,X]$,
    \begin{equation*}
        \left|\sum_g w_{g,j}e^{-\alpha_g x}-\frac{1}{(x+a)^j}\right|\leq \frac{\epsilon}{(x+a)^j}\,.
    \end{equation*}
    In the limit $\epsilon\to 0$ for fixed $J_1,J_2$, then
    \begin{equation*}
        N_g=\frac{\ln(1/\epsilon)}{\pi^2}\left(\ln\left(1+\frac{X}{a}\right)+\frac{\ln(1/\epsilon)}{J_1}\right)(1+o(1))
    \end{equation*}
    uniformly in $X$.
    \label{lem:exponential_sums}
\end{lemma}

\begin{proof}
    Fix a $j$ and $x$, and let $y=x+a\in[a,X+a]$. The gamma function with $t=e^v/y$ yields
    \begin{equation}
        \frac{1}{(x+a)^j}=\frac{1}{\Gamma(j)}\int_0^\infty t^{j-1} e^{-yt}dt=\frac{1}{y^j}\int_{-\infty}^\infty \varphi_j(v)dv\,,
    \end{equation}
    where $\varphi_j(v)=e^{jv-e^v}/\Gamma(j)$. Also,
    \begin{equation}
        \sum_g w_{g,j}e^{-\alpha_g x}=\frac{h}{y^{j}}\sum_g \varphi_j(v_g)\,,
    \end{equation}
    when setting $v_g=\ln(\alpha_g y)$. The $v_g$ constitute a finite section of the infinite grid $v_1+h\mathbb{Z}$ and satisfy $v_1\leq V_1$ and $v_{N_g}\geq V_2$ for every $y\in [a,X+a]$. The relative error is thus bounded above by the sum over the error in the infinite trapezoidal rule and the two discarded tails.

    On $\text{Im}\:v=b$ where $|b|< \pi/2$, then $|\varphi_j(v+ib)|=e^{jv-e^v\cos b}/\Gamma(j)$ which vanishes in the limit $|\text{Re}\: v|\to\infty$ and integrates to $(\cos b)^{-j}$. Using Theorem 5.1 of Ref.~\cite{Trefethen:2014a} for $w(v)=\varphi_j(v +v_1)$ on the strip $|\text{Im}\:v|<\beta=\pi/2-jh/2\pi$, with $(\cos\beta)^{-j}$ as the constant bounding $\int|w(v+ib)|dv$ for $|b|<\beta$, the relative error from the trapezoidal rule is bounded by $2(\cos \beta)^{-j}/(e^{2\pi\beta/h}-1)$. In order for this bound to apply, we need $\beta>0$ which holds since $jh\leq J_2h<\pi^2$. Then, using the fact that $u>J_2+\ln 2$, we have $e^{2\pi\beta/h}=e^u-j\geq 2$, and $\cos\beta=\sin(jh/2\pi)\geq jh/\pi^2$ by Jordan's inequality. Putting these together, the relative error from the trapezoidal rule is at most $4(eu/j)^j e^{-u}\leq 4(eu/J_2)^{J_2}e^{-u}=\epsilon/2$.

    Now for the error in the discarded tails, first note that $\varphi_j$ increases on $(-\infty,\ln j)$ and decreases on $(\ln j,\infty)$. For the left tail, $v_1\leq V_1<0\leq \ln j$ so discarding contributes an error at most
    \begin{equation}
        \int_{-\infty}^{V_1}\varphi_j(v)dv=\frac{1}{\Gamma(j)}\int_0^{e^{V_1}}\tau^{j-1}e^{-\tau}d\tau \leq \frac{e^{jV_1}}{j!}\leq \frac{\epsilon}{4}\,.
    \end{equation}
    Similarly, for the right tail, $v_{N_g}\geq V_2\geq\ln J_2$, so discarding contributes an error at most
    \begin{equation}
        \int_{V_2}^\infty \varphi_j(v)dv=e^{-e^{V_2}}\sum_{r<j}\frac{e^{rV_2}}{r!}=e^{-e^{V_2}/2}\sum_{r<j} 2^r e^{-e^{V_2}/2}\frac{(e^{V_2}/2)^r}{r!}\leq 2^{J_2}e^{-e^{V_2}/2}=\frac{\epsilon}{4}\,.
    \end{equation}
    Summing the three relative error contributions achieves total relative error $\epsilon$.

    For the asymptotic expression for $N_g$, the defining equation gives $u=\ln(1/\epsilon)+\mathcal{O}(J_2\ln(\ln(1/\epsilon)))$ and $V_2-V_1=\ln(4/\epsilon)/J_1+\mathcal{O}(\ln(\ln(1/\epsilon)))$. Substituting into $N_g=(u/\pi^2)(\ln(1+X/a)-V_1+V_2)+\mathcal{O}(1)$ yields the stated form.
\end{proof}

This allows us to convert every pole into a finite sum of $N_g$ Gaussians, each of which factorizes over the three axes. The result is an approximation to the radial component of the wavefunction to \emph{relative} error, which is important in Theorem~\ref{thm:bond_dimension} to control scaling in $\Lambda_b$. We note that the $1+o(1)$ correction in the asymptotic case converges slowly, so in practice, one should employ the defining expression for $N_g$.

This also demonstrates the origin of the additional grid-dependent factor over the results of Ref.~\cite{Huggins:2025a}. No finite exponential sum can achieve a uniform relative error on $[0,\infty)$, necessitating the restriction to $x\in[0,X]$. The number of terms $N_g$ thus depends on $X$ which in turn is fixed by the grid through the maximum momentum $X=3K^2$. We will describe an optional cutoff which can remove this dependence following Theorem~\ref{thm:bond_dimension}.

\begin{lemma}[1D Gaussian Factor]
    Let $t>0$ and $\delta\in(0,1)$. Set $\lambda_\delta=\ln(1/\delta)$, $q=\lceil4\lambda_\delta\rceil$, and $\mathcal{T}_q(\tau)=\sum_{r=0}^{q-1}(-\tau)^r/r!$. On one axis register let $\mathcal{G}(k)=e^{-tk^2}$ for $k=(-1)^s\Delta k\:\mu$. Define $\bar{\mathcal{G}}(k)=\mathcal{T}_q(tk^2)$ for $tk^2\leq \lambda_\delta$ and $\bar{\mathcal{G}}(k)=0$ otherwise. Then $|\bar{\mathcal{G}}-\mathcal{G}|\leq \min(\delta,\mathcal{G})$ and $|\bar{\mathcal{G}}|\leq 2\mathcal{G}$, and for every interior cut, $\textup{rank}_c\bar{\mathcal{G}}\leq 2q+1$.
    \label{lem:gaussian}
\end{lemma}

\begin{proof}
    If $tk^2>\lambda_\delta$, then $|\bar{\mathcal{G}}-\mathcal{G}|=\mathcal{G}<\delta$. If $\tau=tk^2\leq \lambda_\delta$, then $\mathcal{G}\geq \delta$ and the remainder of the Taylor series is $|\bar{\mathcal{G}}-\mathcal{G}|\leq \tau^q/q!\leq(e\lambda_\delta/q)^q\leq (e/4)^{4\lambda_\delta}<e^{-\lambda_\delta}=\delta$ using the fact that $q!\geq (q/e)^q$ and $4\ln(4/e)>1$. In either case, $|\bar{\mathcal{G}}|\leq \mathcal{G}+\min(\delta,\mathcal{G})\leq 2\mathcal{G}$.

    To bound the rank, consider a cut after $n_<\geq 0$ qubits (and the sign qubit). Index the rows by $(s,\mu^<)$ and columns by $\mu^>\in[0,2^{n_p-1-n_<})$. Admissible magnitudes form an interval $[0,\mu_\delta]$ with $\mu_\delta=\min(\lfloor \sqrt{\lambda_\delta/t}/\Delta k\rfloor,2^{n_p-1}-1)$. For an index whose block $\mu^<+[0,2^{n_p-1-n_<})$ is in the interval, the corresponding row is $\mathcal{T}_q(t\Delta k^2(\mu^<+\mu^>)^2)$, a polynomial in $\mu^>$ of degree $2q-2$, so all such rows lie in the $(2q-1)$-dimensional space of polynomials of degree at most $2q-2$ in $\mu^>$. Any block disjoint from the interval contributes a zero row and at most one block straddles $\mu_\delta$ whose row is the same for either sign qubit. Finally, the row corresponding to $-0$, indexed by $(s=1,\mu^<=0)$ differs from the row indexed by $(s=0,\mu^<=0)$ by a multiple of the unit vector at $\mu^>=0$. Therefore, $\text{rank}_c\bar{\mathcal{G}}\leq (2q-1)+2=2q+1$.
\end{proof}

In Ref.~\cite{Huggins:2025a}, the analogous one-dimensional factor is a degree $m-1$ polynomial with $m\geq e^2K^2/2\gamma_G$. The signed-integer corollary states a bond dimension of $2m+3$, accounting for the nonnegative terms, nonpositive terms, and the $-0$ correction. At leading order, our construction is a factor of $2$ smaller in bond dimension, resulting from the fact that our Gaussians are even in $k$.

\begin{theorem}[Plane-Wave MPS of Class-$\mathcal{H}$ Orbitals]
    Let $A_H\in\mathcal{H}_l(\kappa,J)$ be as in Definition~\ref{def:class-H_orbitals} and let $\epsilon\in(0,1)$. Set $\epsilon_\Lambda=\epsilon/2\Lambda_b$, $\delta=(\epsilon/(14(1+\epsilon_\Lambda)2^J\Lambda_b))^2$, and $q=\lceil 4\ln(1/\delta)\rceil$. Let $N_g$, $\alpha_g$, and $w_{g,j}$ be as in Lemma~\ref{lem:exponential_sums} with $a=\kappa^2$, $X=3K^2$, accuracy $\epsilon_\Lambda$, $J_1=l+2$, and $J_2=J$. Let $\bar{\mathcal{G}}_g$ be as in Lemma~\ref{lem:gaussian} with $t=\alpha_g$. Then the vector $\Psi(\bm{k})=S_{lm}(\bm{k})\sum_{g=1}^{N_g} c_g\bar{\mathcal{G}}_g(k_x)\bar{\mathcal{G}}_g(k_y)\bar{\mathcal{G}}_g(k_z)$ with $c_g=\sum_j b_j w_{g,j}$ satisfies
    \begin{equation*}
        D(\Phi_H,\Psi)\leq \epsilon\,,\qquad M[\Psi]\leq N_g(2q+1)\left\lfloor \frac{(l+2)^2}{4}\right\rfloor\,,
    \end{equation*}
    and $D(\Phi,\Psi)\leq \epsilon_H+\epsilon$ for any target $\Phi$ satisfying $D(\Phi,\Phi_H)\leq \epsilon_H$. In the limit $\epsilon\to 0$,
    \begin{equation*}
        N_g=\frac{1}{\pi^2}\ln \frac{2\Lambda_b}{\epsilon}\left(\ln\left(1+\frac{3K^2}{\kappa^2}\right)+\frac{1}{l+2}\ln\frac{2\Lambda_b}{\epsilon}\right)(1+o(1))\,,
    \end{equation*}
    and $q=8\ln(2^J\Lambda_b/\epsilon)+\mathcal{O}(1)$. Therefore, at fixed $J$ and $\kappa L$,
    \begin{equation*}
        M[\Psi]=\mathcal{O}\left(\left\lfloor \frac{(l+2)^2}{4}\right\rfloor\left(n_p+\ln\frac{\Lambda_b}{\epsilon}\right)\ln^2\frac{\Lambda_b}{\epsilon}\right)\,.
    \end{equation*}
    \label{thm:bond_dimension}
\end{theorem}

\begin{proof}
    For a cut interior to axis $d$, the product $\bar{\mathcal{G}}_g(k_x)\bar{\mathcal{G}}_g(k_y)\bar{\mathcal{G}}_g(k_z)$ has the rank of $\bar{\mathcal{G}}_g(k_d)$, which from Lemma~\ref{lem:gaussian} is at most $2q+1$. For a cut between axes, its rank is one. Using~\ref{P1}, the sum over $g$ then has rank at most $N_g(2q+1)$. Multiplying by $S_{lm}$ from Lemma~\ref{lem:angular} completes the proof for the upper bound of $M[\Psi]$.

    Let $F(k)=\sum_g c_g e^{-\alpha_g k^2}$. Since $|\bm{k}|^2\in[0,X]$ on $\mathbb{G}$, then applying Lemma~\ref{lem:exponential_sums} for each $j$ and summing with weights $b_j$ yields $|F-A_H|\leq \epsilon_\Lambda A_H^\text{abs}$. For each $g$, let $\mathcal{G}_d=e^{-\alpha_g k_d^2}$ and $\bar{\mathcal{G}}_d$ be its approximation. By Lemma~\ref{lem:gaussian}, we have $|\bar{\mathcal{G}}_d-\mathcal{G}_d|\leq \min(\delta,\mathcal{G}_d)\leq \sqrt{\delta \mathcal{G}_d}$ and $|\bar{\mathcal{G}}_d|\leq 2\mathcal{G}_d\leq 2\sqrt{\mathcal{G}_d}$. Telescoping the sum over the three axes yields $|\prod_d \bar{\mathcal{G}}_d-\prod_d \mathcal{G}_d|\leq (4+2+1)\sqrt{\delta}e^{-\alpha_g|\bm{k}|^2/2}$. Then applying Lemma~\ref{lem:exponential_sums} at $x/2\in[0,X]$, with $(x/2+\kappa^2)^{-j}\leq 2^j(x+\kappa^2)^{-j}$, gives $\sum_g|c_g|e^{-\alpha_g x/2}\leq(1+\epsilon_\Lambda)2^J A_H^\text{abs}$. Pointwise on $\mathbb{G}$ it follows that $|\Phi_H-\Psi|\leq (7\sqrt{\delta}(1+\epsilon_\Lambda)2^J+\epsilon_\Lambda)A_H^\text{abs}|S_{lm}|=(\epsilon/\Lambda_b)A_H^\text{abs}|S_{lm}|$. Therefore, $\|\Phi_H-\Psi\|\leq\epsilon\|\Phi_H\|$ and $D(\Phi_H,\Psi)\leq\epsilon$ via~\ref{P2}. The statement for general $\Phi$ follows since the trace distance is a metric. The same argument follows for any upper bound on $\Lambda_b$.

    Finally, the asymptotic expression follows from Lemma~\ref{lem:exponential_sums} with $X/a=3K^2/\kappa^2=3\pi^2 4^{n_p}/(\kappa L)^2$ and that of $q$ follows from the definition of $\delta$.
\end{proof}

In summary, the radial component $A_H$ can be approximated with $N_g$ Gaussians, each of which costs a factor of $2q+1$ on the axis being cut, and the angular component $S_{lm}$ contributes a factor quadratic in the angular quantum number $l$. For the MPS state-loading algorithm of Ref.~\cite{Huggins:2025a}, $\tilde{\mathcal{O}}(n_p M^{3/2})$ Toffoli gates are needed, and combining this with Theorem~\ref{thm:bond_dimension}, we require $\tilde{\mathcal{O}}(n_p^{5/2})$ Toffoli gates per orbital at fixed $\Lambda_b/\epsilon$. This is polylogarithmic in $N$ rather than linear for Givens-rotation state preparation.

Since $M$ was bounded via a product of three independently bounded terms, it is not expected to be tight. Standard tensor-train rounding methods can be used to reduce $M$ further in practice. Additionally, we can remove the dependence on $n_p$ from $N_g$ by the following approximation. Replace $\bar{\mathcal{G}}_g$ with $\bar{\mathcal{G}}_g\cdot \mathbbm{1}[|k_d|\leq K_c]$ for some $K_c\leq K$. Then set $X=3K_c^2$ in Lemma~\ref{lem:exponential_sums}. This causes $\Psi$ to vanish beyond $K_c$, but establishes $N_g=\mathcal{O}(\ln^2(\Lambda_b/\epsilon)/(l+2))$, independent of $n_p$ as in Ref.~\cite{Huggins:2025a}.

\end{document}